\documentclass[a4paper,fleqn]{cas-sc}
\usepackage[authoryear,longnamesfirst]{natbib}

\usepackage[english]{babel}
\usepackage[utf8]{inputenc}
\usepackage{amsmath}
\usepackage{amssymb}
\usepackage{graphicx}
\usepackage{subcaption}
\usepackage{array}
\usepackage{comment}
\usepackage{diagbox}
\usepackage{xcolor}
\usepackage{parskip}
\usepackage{siunitx}
\DeclareSIUnit{\Molar}{M}

\begin{document}
\shorttitle{Spike Train Spotting}
\shortauthors{Rebecchi et al.}
\title[mode=title]{Spike Train Spotting: a novel method to infer synaptic connectivity in brain organoids}

\author[1]{Gregorio Rebecchi}
\cormark[1]
\ead{gregorio.rebecchi@univ-cotedazur.fr}

\author[1]{Moses Mugonza}

\author[1]{Gilles Scarella}

\author[3]{Cuong Phi}

\author[4]{Evgenia Kartsaki}

\author[5]{Michèle Studer}

\author[5]{Michele Bertacchi}
\fnmark[1]

\author[2]{Ingrid Bethus}
\fnmark[1]

\author[1]{Patricia Reynaud-Bouret}
\cormark[2]
\fnmark[1]
\ead{Patricia.Reynaud-Bouret@univ-cotedazur.fr}

\affiliation[1]{organization={Laboratoire J.A. Dieudonné, Université Côte d'Azur},
    city={Nice}, country={France}}
\affiliation[2]{organization={IPMC, Université Côte d'Azur},
    city={Valbonne}, country={France}}
\affiliation[3]{organization={Kyoto University},
    city={Kyoto}, country={Japan}}
\affiliation[4]{organization={Inria, Université Côte d'Azur},
    city={Sophia Antipolis}, country={France}}
\affiliation[5]{organization={IBV, Université Côte d'Azur},
    city={Nice}, country={France}}

\cortext[1]{Corresponding author}
\cortext[2]{Corresponding author}
\fntext[1]{These authors contributed equally to this work.}

\begin{abstract}
Inferring synaptic connectivity from extracellular spike train recordings is a challenge in neuroscience, with direct implications for understanding how neural circuits learn, adapt, evolve. High-density microelectrode arrays (HD-MEAs) now enable to record hundreds to thousands of neurons simultaneously, yet the problem of reliably reconstructing the underlying connectivity from such data remains open. In our work we first benchmark two families of inference methods — covariance-based approaches (GLMCC and ShinGLMCC) and a Hawkes process-based method named Spike Train Spotting (STS). We simulate spike train data via NEST simulator, testing various network sizes and connectivity densities. Two benchmarking regimes are generated: an idealised regime and a more realistic one. Such benchmarking shows that covariance-based approaches are limited in accuracy and robustness across different setups and conditions. On the other hand, STS, if adequately tuned via bootstrapping, achieves higher performance. In general, the quality of the reconstruction degrades substantially under realistic conditions, particularly for denser networks. 

\noindent
We then apply STS to HD-MEA recordings of human 3D brain organoids, reconstructing their connectivity with a confidence level and an error estimate, and inferring the identity of each cell from its connections. Pharmacological manipulation supports the inferred connectivity.

\noindent
Overall, we provide a novel method that, without prior knowledge of the recorded network, uses spike trains to estimate synaptic and polysynaptic properties and characterize neural networks. It also provides an indicator of the reliability of the reconstruction, offering a powerful tool for inferring network structure from spike-train recordings.
\end{abstract}


\begin{highlights}
\item Hawkes process outperforms covariance methods for synaptic connectivity inference
\item Performance degrades in large, dense networks and under partial network observability
\item Bootstrap calibration selects the sparsity level without ground truth
\item Inferred connectivity discriminates between dorsal and ventral human brain organoids
\end{highlights}

\maketitle

\section{Introduction}
Over the last decades, electrophysiological techniques have dramatically increased the number of neurons that can be recorded extracellularly at the same time. The acceleration was such that this trend was compared to Moore's Law, with the number of simultaneously recorded neurons doubling roughly every 7 years \citep{urai2022large}. Neuropixels probes are capable of recording several hundreds of neurons in freely moving animals \citep{jun2017fully}. Recordings in humans have also developed rapidly in recent years \citep{liu2025innovative}. For cell cultures, recent high-density microelectrode arrays (HD-MEAs) provide hundreds of thousands of recording electrodes, enabling the simultaneous extracellular recording of thousands of cells in vitro with remarkable spatial and temporal resolution \citep{suzuki2023large}.

At the same time, brain organoids have emerged as an \textit{in vitro} technique for studying physiological and pathological neural activity \citep{park2019organoids}. These three-dimensional tissues, grown from pluripotent stem cells, self-organise into structures that recapitulate key aspects of human brain development and architecture \citep{hongxi2025human}, offering an experimentally tractable model of neural circuit formation and maturation \citep{chiaradia2020brain}. Unlike acute or short-term preparations, organoids can be maintained and monitored over weeks, months and, under optimised conditions, even years. This allows the longitudinal investigation of neural network development, from the emergence of spontaneous electrical activity and the progressive organisation of functional connections to later stages of neuronal maturation and age-associated changes \citep{trujillo2019complex, gordon2021long,faravelli2026human}. This is of utmost interest for the neuroscientific community since it enables the link between electrophysiological activity changes, neural development, and eventually simple learning processes taking place in brain organoids.

Brain organoids can also be used to investigate the cellular and molecular bases of neurological and neurodevelopmental disorders and their impact on neural network formation and function \citep{di2017use,eichmuller2022human}. As an example, alterations in excitatory/inhibitory balance have been implicated in epilepsy, autism spectrum disorders and intellectual disability, and organoid models have revealed disease-associated changes in neuronal differentiation and network activity \citep{culotta2020exploring,mariani2015foxg1,samarasinghe2021identification}. However, linking these cellular and molecular alterations to changes in neuronal connectivity remains challenging, as current approaches such as calcium imaging and MEA recordings provide information on network activity but do not directly identify the synaptic interactions underlying it \citep{gu2024functional}.

The architecture and dynamics of synaptic networks have informed the design of artificial neural systems. The analogy between synaptic plasticity in biological neural networks (whereby connections are strengthened or weakened according to their role in neural activity), and gradient-based learning in artificial neural networks (whereby connection weights are adjusted to minimise a loss function) has been a productive thread of research in computational neuroscience and machine learning alike \citep{lillicrap2020backpropagation}. More recently, rather than imitating biological networks, researchers have begun to use them directly as ``biocomputers'', that is, as input–output systems capable of solving computational tasks \citep{kagan2022vitro}. Central to both lines of research is synaptic plasticity, widely regarded as the cellular basis of learning and memory: it is through changes in individual connections between neurons that a network acquires the capacity to store and retrieve information \citep{abbott2000synaptic}. It follows that understanding how a biological network learns comes down, at least in part, to understanding how its synaptic connectivity evolves over time. Brain organoids are particularly attractive in this respect, owing to their long lifespan and three-dimensional structure \citep{smirnova2023organoid, jordan2024open}. The potential of assessing their connectivity for computational purposes has already been explored \citep{robbins2026goal}, and recent findings suggest that their network activity can be efficiently modulated, with direct consequences for the synchronicity of spontaneous activity \citep{alam2025human}. Hence, assessing the synaptic connectivity of organoids is therefore fundamental in two respects: from a modelling point of view, to better understand the role of synapses and their plasticity in learning over long timescales, up to the lifetime of the organoid; and from an applied point of view, to optimise the inputs delivered to these biocomputers so that they learn as effectively as possible.

The most detailed description of the connectivity of a biological network lies at the synaptic scale. However, the ability to identify synaptic interactions between different neurons solely from extracellular recordings obtained with HD-MEAs, without further manipulation, remains an open problem. If one could reliably infer from HD-MEA recordings which cells are connected and with what strength, this would provide a tool to track network plasticity in a non-invasive fashion, making it possible to monitor changes in network connectivity and function over time. Here, we address this challenge by developing a method to infer synaptic interactions directly from HD-MEA spike trains recordings.

Extracting spike times from extracellular recordings and isolating single neurons from noisy, crowded signals (spike sorting) has been studied extensively in neuroscience \citep{yger2018spike,pachitariu2024spike}. However, how to reconstruct synaptic connectivity from spike train data remains far from trivial. The available signal — the timing of action potentials — is an indirect and noisy readout of the underlying interactions. A comprehensive overview of the approaches developed to address this problem is given in \cite{kobayashi2025inference}, which organises existing methods into two broad families: covariance-based approaches, which infer connectivity from the statistical structure of pairwise spike coincidences, and model-based approaches, which embed the network activity in an explicit generative model and estimate connectivity from the parameters of that model. Previous works \citep{kobayashi2019reconstructing,donner2024ensemble} considered fully-observed networks recorded for long periods of time. It is not clear how much the robustness of estimation is affected when a subset of neurons is not directly measured, in a brain organoid like setting, and when recordings are considerably shorter.

Covariance-based methods have been used to reconstruct synaptic interactions for decades. The classical approach consists of looking at the cross-correlogram (CC) of two neurons — a histogram of the time lags between their respective spikes. A putative synaptic interaction is estimated if the CC is significantly different from a baseline expected under independence \citep{kobayashi2025inference}. The practical difficulty lies in how this baseline is estimated and how the comparison is made statistically rigorous. Tuleau-Malot and collaborators addressed a specific failure mode of the standard approach \citep{tuleau2014multiple}: the classical binned coincidence count is sensitive to the choice of bin size and prone to discretisation artefacts, so the authors replaced it with a delayed coincidence count, derived its asymptotic Gaussian distribution, and embedded the resulting tests within a multiple testing framework controlling the False Discovery Rate. Next, \cite{albert2016surrogate} pushed this line of work further by examining the generation of surrogate data through trial-shuffling to prevent the use of any model. They showed that shuffling must be applied to centred quantities — those with zero mean under independence — in order for the resulting p-values to actually control the false positive rate, a condition that naive implementations routinely violate. Both approaches, however, test neuron pairs in isolation, without jointly accounting for the activity of the rest of the network. Such background activity, depending on the context, is not negligible: it has been shown mathematically that when the hidden network is too large, the method loses accuracy \citep{tchouanti2026separation}.

An existing algorithm to estimate synaptic connectivity through CCs comes from Shinomoto and colleagues, who developed multiple methods to achieve this. The GLMCC method presented in \cite{kobayashi2019reconstructing} applies a generalised linear model directly to the CC of each pair of neurons, decomposing the observed correlation into a component attributable to the monosynaptic connection between the two cells and a background term capturing the common drive from the rest of the network. In \cite{tsubo2024nondifferentiable} the authors subsequently refined this framework with ShinGLMCC. ShinGLMCC is an updated version of GLMCC, that considers the fact that heavily synchronised networks can have unconnected neurons with high values of CCs. 

Model-based methods have also been tested. Lambert and colleagues \citep{lambert2018reconstructing} proposed a multivariate approach based on Hawkes processes, where the probability of emitting a spike of every recorded neuron is modelled as a function of the recent activity of all other neurons simultaneously. Interactions are represented as piecewise constant functions over a set of time bins and estimated jointly via a LASSO-penalised least-squares criterion, which promotes sparse solutions and allows both excitatory and inhibitory connections to be identified without requiring prior knowledge about the network. Unlike pairwise CC methods, this framework explicitly accounts for indirect and common-input effects by modelling the full multivariate spike train process. 

Beyond the covariance-based and Hawkes process-based approaches compared in this work, a broader landscape of model-based methods for connectivity inference exists, as reviewed comprehensively in \citet{kobayashi2025inference}. Among these, \cite{donner2024ensemble} provide a systematic benchmarking of several inference algorithms — including transfer entropy, a directed spike time tiling coefficient, and a generalised linear model for point processes — and demonstrate that most of these alternatives perform poorly relative to covariance-based approaches such as GLMCC across a range of dynamical regimes. Donner and colleagues further introduce an ensemble artificial neural network (eANN) trained on the aggregated output of multiple inference methods, which achieves improved reconstruction accuracy. However, this approach  is computationally demanding, requires a dedicated training phase on ground-truth simulations, and — crucially — outputs only the presence or absence of a synaptic connection, without providing any information on its strength. 

Assessing the accuracy of synaptic inference on biological data is inherently challenging. While patch clamp electrophysiology offers the most direct experimental window into synaptic connectivity — by injecting a controlled current into a target neuron and measuring the resulting voltage or current responses in neighbouring cells, thereby revealing the presence and sign of direct synaptic connections at the single-cell level — this approach is painstaking, low-throughput, and practically limited to a handful of simultaneously probed pairs. Moreover, after traditional patch-clamp the patched cell dies out shortly after testing, preventing longitudinal study of plasticity. Patch clamp cannot scale to the population-level connectivity maps that HD-MEA recordings promise to unlock, and it does not provide access to the full ground truth structure of a network. Given the difficulties of having access to the ground truth connectivity on biological data, we use simulated data. By generating synthetic networks with fully specified connectivity — where every synaptic weight, sign, and delay is known by construction — we gain access to the ground truth that biological preparations cannot offer. This allows us to evaluate each estimation method against the actual underlying structure of the data.

When comparing simulated and real data, three fundamental discrepancies must be accounted for, each of which degrades the conditions under which connectivity inference is performed. The first concerns the observability of the network. In certain experimental preparations — 3D brain organoids adhering to a 2D recording surface being a prominent example — only a subset of the active neurons can be recorded simultaneously. Because connectivity inference methods implicitly assume that the observed spiking activity reflects the full causal structure driving each neuron, failing to account for unobserved units introduces systematic bias: hidden neurons act as latent common drivers, inducing apparent correlations between recorded pairs that do not correspond to direct synaptic connections. Any reconstruction method applied to such data must therefore deal with a partially hidden network, where the unrecorded population contributes to the dynamics in ways that cannot be directly measured or controlled for. The second discrepancy relates to recording duration. In simulation, one can run arbitrarily long experiments and supply an estimation algorithm with as much data as convergence demands. In laboratory settings, high data availability is not granted. The duration of recordings is limited by several factors, including the viability and stability of the biological system over time. In some recording setups, for instance, cultures may progressively heat up during acquisition, altering the neuronal dynamics one aims to characterize. Beyond biological considerations, there are also hard practical limits imposed by data volume. A one-hour recording of one thousand electrodes sampled at 20 kHz generates on the order of hundreds of gigabytes of raw data, placing non-trivial demands on storage, transfer, and pre-processing pipelines. Furthermore, if the goal is not merely to reconstruct a static connectivity map but to track its evolution over time — which is scientifically motivated given the intrinsically plastic nature of synaptic interactions — then the estimation method must be capable of delivering reliable results on recordings of tens of minutes, rather than hours, so that successive snapshots of the network can be compared meaningfully within a practical experimental workflow. The third discrepancy arises from the density of modern HD-MEAs. Recordings produced by HD-MEAs can lead to doubled traces, where one neuron is perceived as multiple units. A main reason for this redundancy is the high density of the electrodes mesh. Modern HD-MEAs have electrode pitches (minimum distance between two electrodes) on the order of magnitude of 10 $\mu$m, which is smaller than the spatial extent of a neuron, including its soma and proximal processes. Consequently, the activity of a single neuron can be detected by multiple neighbouring electrodes. Despite considerable advances in spike sorting methodology, wrong attributions of one neuron to multiple different units can still persist. Duplicate neurons — one biological source appearing as multiple spike trains in the sorted output — introduce spurious, near-perfectly correlated pairs into the dataset, which connectivity inference algorithms are liable to misinterpret as strongly coupled units. To address this, the Hawkes-based pipeline has been augmented with a cross-correlogram filtering step designed to detect and discard such duplicates. It is relatively easy to identify duplicates: spikes from a putative neuron are very often followed (or anticipated) by a spike event in another time series. Such a correlation differs qualitatively from a synaptic interaction: the lag between the two spikes is nearly constant and tightly concentrated. Therefore, a specific and fixed interval between the two events arises, enabling the detection and filtering of doubled units.

These three considerations motivated the design of our two benchmarking regimes. An ideal case simulated scenario — in which the entire network is observed, recordings last 90 minutes, and no duplicate neurons are present — establishes an upper bound on achievable performance. This is the setting of most previous studies \citep{kobayashi2019reconstructing,donner2024ensemble}. A lab case simulated scenario — in which a proportion of the neurons are hidden, recording duration is limited to 15 minutes, and a proportion of units appear as duplicates — approximates the conditions routinely encountered in practice and provides a more robust assessment of each method's utility for real experimental data.

In this work, we propose an approach which we call Spike Train Spotting (STS) that, using spike trains, combines Hawkes methods and cross-correlogram-based analysis to reconstruct network connectivity. STS is first benchmarked the simulated data presented above, assessing its performance against GLMCC and ShinGLMCC. The same estimation is then applied to spike trains of 3D brain organoids. Through spike sorting we identify active neural units and localises them, then our method detects synaptic connections, distinguishing excitatory and inhibitory synaptic contributions. By analysing the number of synaptic outputs and distinguishing monosynaptic from polysynaptic interactions, the method also provides an estimate of the underlying network structure. Overall, we propose a new approach to reconstruct neural network organisation from electrophysiological activity (consisting of simple recorded spike trains, with no prior knowledge of network structure or neuronal localisation), enabling the study of how network development and function vary across physiological models, including organoids with different regional identities, as well as pathological models of disease-specific organoids.

\section{Results on simulated data}
Different synaptic detection methods are compared, evaluating their performance in two simulated setups, representing ideal or realistic conditions.

\subsection{Covariance based methods}
The first family operates on pairwise cross-correlograms (CCs) \citep{kobayashi2019reconstructing}. For a directed pair of neurons $(i, j)$, the empirical cross-correlogram $C_{ij}(\tau)$ measures the lagged covariance between the spike trains of neuron $i$ and neuron $j$ at lag $\tau$:
\begin{equation}
C_{ij}(\tau) = \sum_{\substack{T_i \in N^i \\ T_j \in N^j}}
\mathbb{1} _{\tau \le T_j - T_i < \tau + \Delta}
\end{equation}

where $N^i$ is the spike train of neuron $i$ and $\Delta$ is the discretisation resolution. GLMCC models the expected correlogram under a null hypothesis of no synaptic interaction as a smooth baseline $\hat{C}_{ij}(\tau)$, and detects interactions by identifying statistically significant deviations from this baseline at short lags, consistent with monosynaptic transmission ($\sim$1--7 ms). If the empirical correlogram exceeds the baseline at positive lags, an excitatory synapse $i \to j$ is inferred; if it falls below, an inhibitory synapse is inferred. The output is a real-valued interaction matrix $A_{\text{GLMCC}} \in \mathbb{R}^{n \times n}$ where each entry $(A_{\text{GLMCC}})_{ij}$ encodes the sign and magnitude of the inferred interaction, which is then reduced to
\begin{equation}
(A^{red}_{\text{GLMCC}})_{ij} =
\begin{cases}
-1 & \text{if } (A_{\text{GLMCC}})_{ij} < 0 \\
0  & \text{if } (A_{\text{GLMCC}})_{ij} = 0 \\
1  & \text{if } (A_{\text{GLMCC}})_{ij} > 0
\end{cases}
\label{eq:reduction-formula}
\end{equation}
\noindent
ShinGLMCC refines this framework by modifying the behaviour of the modelled baseline $\hat{C}_{ij}(\tau)$ in the vicinity of lag zero \citep{tsubo2024nondifferentiable}. Standard cross-correlograms can exhibit a cusp — a sharp, non-differentiable feature around $\tau = 0$ — that is not attributable to direct synaptic transmission but can nonetheless distort the inference. ShinGLMCC introduces a nondifferentiable component into the baseline model to take into account this phenomenon, reducing false positives near zero lag. Its output matrix $A_{\text{s-GLMCC}} \in \mathbb{R}^{n \times n}$ is reduced identically to GLMCC. Note that both methods reduce the description of each directed pair to a single scalar: they capture the sign and strength of an interaction, but carry no information about the temporal profile of the synaptic influence — the latency at which it acts or how it evolves over time.

\subsection{STS}
\label{STS-intro}
\noindent
STS estimation relies on the framework described in \cite{lambert2018reconstructing}. In their work, Lambert and colleagues model the spiking activity of each neuron $i$ as a Hawkes process \citep{hawkes1971point} with conditional intensity
\begin{equation}
\lambda_i(t) = \left( \mu_i + \sum_{j = 1}^n \sum_{T_j \in N^j,T_j<t} h_{j \to i (t-T_j)} \right)_+
\end{equation}
\noindent
where $\lambda_i(t)$ is the conditional intensity of neuron $i$ at time $t$, $\mu_i \geq 0$ is a baseline spontaneous activity, $N^j$ corresponds to the spike train of neuron $j$, and $h_{i \to j}$ is the interaction function that models the influence of a firing event of neuron $i$ on the excitability of neuron $j$. The interaction function $h_{i \to j}$ is modelled as a piecewise-constant function, with $k$ bins of $\delta$. $\left( \cdot \right)_+$ corresponds to the positive part. In our study we set $k=10$ and $\delta = 2$ms, covering an overall temporal window of possible influence between neurons of 20ms. The Hawkes estimation relies on a hyperparameter $\gamma$ that sets the sparsity of the estimated reconstruction. Specifically, network parameters are estimated by combining a LASSO ($\ell_1$-penalised) regression with a Least-Squares estimation \citep{hansen2015lasso}, where $\gamma$ controls the strength of the penalty and thus the sparsity of the inferred connectivity. Higher values of $\gamma$ impose stronger penalization, shrinking more interaction functions to zero and generating sparser connectivity estimates; lower values allow more interactions to be detected at the cost of potentially introducing false positives. Since the optimal degree of sparsity is not known \textit{a priori} and may vary with network size and connectivity density, we tested five values $\gamma \in \{0.1, 0.5, 1,1.5,2 \}$ to explore the trade-off between sensitivity and precision across different experimental conditions.

Because synaptic transmission between a presynaptic and postsynaptic neuron typically occurs within a few milliseconds \citep{tsodyks1997neural}, we restrict the synaptic label to interactions whose estimated function is nonzero in the early window $\tau \in [0, 4\,\text{ms}]$, operationalised as $h_{i \to j}^1 + h_{i \to j}^2 \neq 0$. Synaptic sign is then assigned as:
\[
\text{excitatory:} \quad h_{i \to j}^1 + h_{i \to j}^2 > 0, \qquad \text{inhibitory:} \quad h_{i \to j}^1 + h_{i \to j}^2 < 0
\]

\begin{figure}
    \centering
    \includegraphics[width = \textwidth]{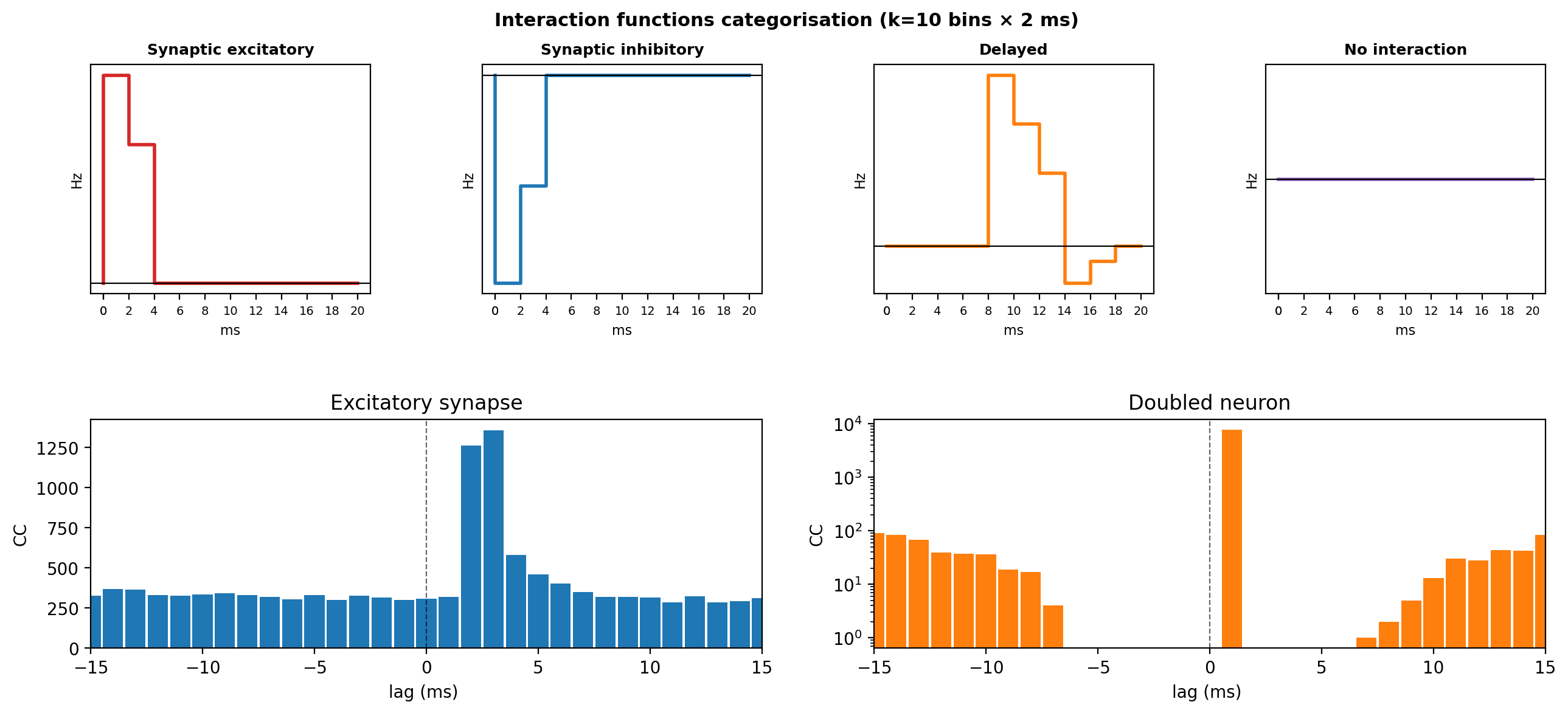}
    \caption{Categorisation of interactions in STS based on $h$ function and cross-correlogram. Top: four different possible kernel structures. From left to right: synaptic excitatory, synaptic inhibitory, delayed excitatory, null interaction. Bottom: comparison of a typical cross-correlogram of two neurons connected by an excitatory synapse (left), and the CC of a neuron recorded twice by neighbouring electrodes (right, log scale).}
    \label{fig:interacs-cat}
\end{figure}

The pipeline is further augmented with a cross-correlogram filtering step to detect duplicate neurons — pairs $(i,j)$ whose spike trains are so sharply correlated that they are most plausibly recordings of the same underlying unit — before producing the final estimated connectivity matrix $\hat{A}_{\text{STS}}^\gamma \in \{-1, 0, 1, 2\}^{n \times n}$, where the value $2$ flags identified duplicates (see more details in Section \ref{Hawkes+CC}). So far, the Hawkes-based reconstruction has been tested for functional connectivity purposes only, on small networks only (fewer than 10 neurons) \citep{lambert2018reconstructing, spaziani2025heterogeneous}. In this work, we test it for the first time on qualitatively bigger networks (up to 1000 neurons). Note that, compared to previous covariance based methods, we have a kernel that provides information about the temporal properties of the interaction. As described later in Section \ref{Hawkes+CC}, we can identify interaction functions $h_{i \to j}$ that are zero in a synaptic timescale (0-4ms) and that at the same time are non zero in a time interval out of the range $[0,4 \text{ms})$. Such interactions are likely to correspond to either spatially distant monosynaptic interactions or polysynaptic relays in which unobserved neurons are bridging indirect neurons' activity. Delayed interactions are labelled either as excitatory or inhibitory by looking at the sign of the sum of the non-zero bins. A visual example of different kernels categorisation is presented in Figure \ref{fig:interacs-cat}. In this example, we see 4 different types of reconstructed $h$ interaction functions. From the left to the right: an excitatory synapse (fast excitation in the first 4ms), an inhibitory synapse (fast inhibition), a delayed interaction (the source neuron affects the target with more than 4ms of delay), and a null interaction (all bins are zero). In the bottom of the figure the cross-correlogram filtering aspect is presented: if two neurons are synaptically connected, the bump in the cross-correlogram value will reflect the temporal properties of the synaptic interaction (left-hand side). Conversely, if one neuron is split into two spike trains, their cross-correlogram looks markedly different (right-hand side).

\subsection{Fully recorded network - 90 minutes recording}
\label{section-res-full}
The quality of the estimation was assessed by observing the performance over the excitatory and inhibitory synapses populations separately. For the excitatory interactions, we measured the True Positive excitatory Rate (TP-eR) and the False Discovery excitatory Rate (FD-eR). TP-eR was calculated as the proportion of correctly identified excitatory synapses among all true excitatory connections, while FD-eR was defined as the proportion of wrongly identified excitatory synapses among all pairs identified as excitatory by the algorithm (see Section \ref{matrices comparison} for formalisations). For inhibitory interactions, two analogous measures were computed: the True Positive inhibitory Rate (TP-iR) and the False Discovery inhibitory Rate (FD-iR). All rates are bounded between 0 and 1.

\begin{figure}
    \centering
    \includegraphics[width = .4\textwidth ]{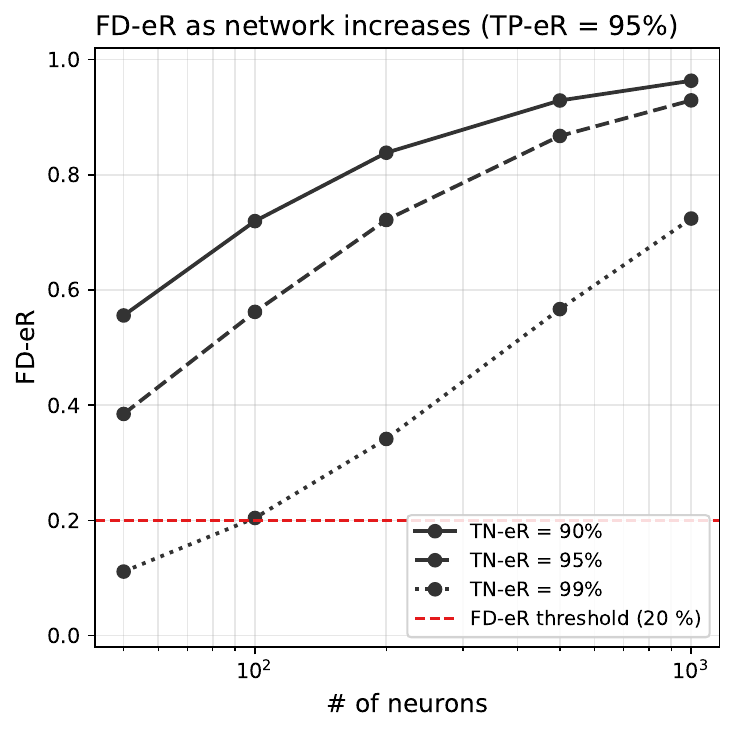}
    \caption{Evolution of FD-eR as a function of number of neurons $n$, computed for three values of the True Negative Rate: TN-eR $= 90\%$, $95\%$, and $99\%$, assuming a fixed TP-eR $= 0.95$. Given the TP-eR and TN-eR, the FD-eR can be computed (see Section \ref{suppl-fder}). The red dashed line marks the $20\%$ FD-eR acceptance threshold used in this study. Even at TN-eR $= 99\%$, the FD-eR exceeds this threshold already at $n \approx 100$ neurons and inflates as $n$ grows.}
    \label{fig:inflation-fdr}
\end{figure}

Two design choices underlie this procedure. First, we gate on FD-eR rather than on the true negative rate (TN-eR). We take the perspective of an experimentalist, for whom every reported synapse is presumed real: a reconstruction with a high FD-eR misleads any downstream interpretation, so we prioritise precision (the fraction of reported synapses that are real, measured by FD-eR) over recall (the fractions of real synapses that are reported, measured by TP-eR). Moreover, with a fixed in-degree the number of absent connections grows quadratically with network size while the number of true synapses grows only linearly, so TN-eR approaches 1 for any estimator as the network grows; high TP-eR and TN-eR can then coexist with a high FD-eR  (Figure~\ref{fig:inflation-fdr}; Section~\ref{suppl-fder}). Second, we base the selection on excitatory synapses. In our simulated setup, 80\% of neurons are excitatory; networks dominated by inhibition may call for a different criterion. For each condition (regime, connectivity level and network size), results are averaged over five simulations with different random seeds.

\begin{figure}
    \centering
    \includegraphics[width=.95\textwidth]{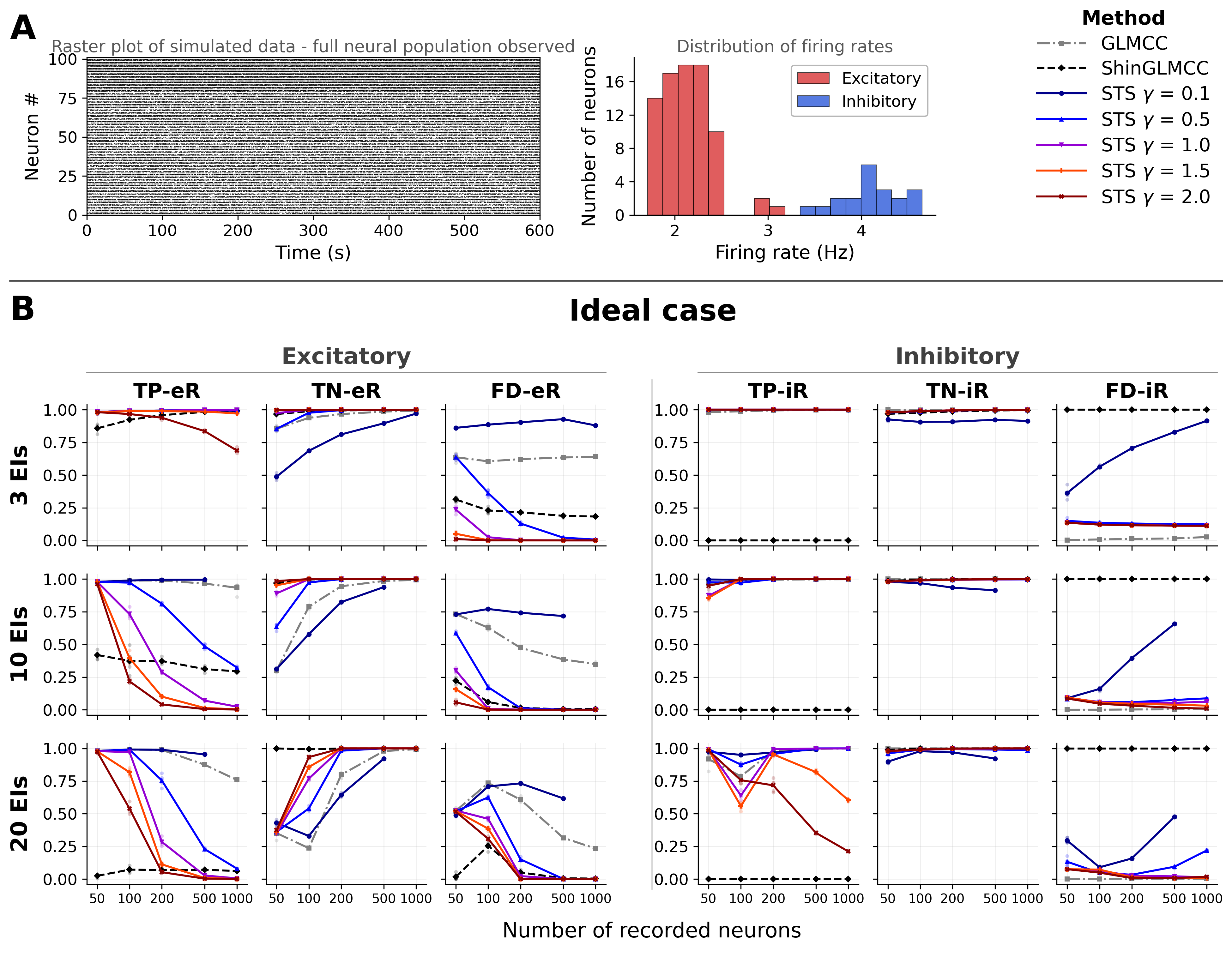}
    \caption{Monosynaptic assessment of a fully observed network.\textbf{ A, top left}: the raster plot of 600s of a simulated network of 100 neurons. The neurons indexed from 1 to 80 are excitatory, the rest (from 81 to 100) are inhibitory. \textbf{A, top right}: distribution of the firing rates of excitatory (in red) and inhibitory (in blue) neurons. The inhibitory population has a higher activity compared to its counterpart. \textbf{B}: quality assessment of monosynaptic connectivity estimation.}
    \label{fig-ideal}
\end{figure}

In the fully recorded condition, no neurons were hidden or duplicated (see Figure \ref{fig-ideal}). Simulation length corresponds to 90 minutes. We tested different connectivities, setting the number of average excitatory inputs (EIs) connections to 3, 10 and 20. These levels were chosen to match the simulated data presented in \cite{kobayashi2019reconstructing} (more details in Section \ref{sec:supp-conn}).

We split the analysis dividing excitatory and inhibitory synapses. Concerning the excitatory ones, at 3 EIs STS reaches very high TP-eR with heterogeneous FD-eR. The sparsity parameter $\gamma$ plays a minor role for detection, but is relevant when it comes to precision: lower values of $\gamma$ generate higher FD-eR, as expected. GLMCC and ShinGLMCC show as well nearly perfect TP-eR, but with non-negligible FD-eR, $\approx 0.6$ and $\approx 0.25$ respectively (Figure \ref{fig-ideal}B, top left). Overall, across different network sizes STS outperforms covariance-based methods. For small networks higher $\gamma$ are better, whereas for bigger networks the ideal $\gamma$ decreases (Table~\ref{table-rec-ideal}). For 10 EIs, performance decreases. STS shows a limited ratio of FD-eR, but as network size increases TP-eR shrinks, with sparser graphs (higher $\gamma$) being the ones mostly affected. GLMCC FD-eR oscillates around $0.5$, ShinGLMCC provides a less biased estimation (low FD-eR), but offering in contrast a limited recall of true interactions (TP-eR between 0.3 and 0.5). STS is the best candidate for excitatory synaptic inference, although no method is capable of reliably reconstructing the underlying connectivity for networks with more than 200 neurons (Table \ref{table-rec-ideal}). Regarding 20 EIs, the estimation is even harder. STS is being affected by the high amount of common inputs, presenting relevant ratios of FD-eR even for small networks, even for sparse $\gamma$ values. Such bias decreases with network sizes. GLMCC is also unable to provide a clean reconstruction (FD-eR always above the 0.2 threshold), despite a good performance in TP-eR. ShinGLMCC largely fails to detect any interaction at all across all network sizes. In this regime, the only network whose reconstruction is retained is for size = 200 neurons, where STS is again the best method for excitatory synaptic retrieval. 

Inhibitory synapses are considerably easier to retrieve. At 3 EIs every STS fit recovers essentially all of them (TP-iR $\approx 1$ at every network size) and the sparsity parameter plays no role whatsoever in detection: the five values of $\gamma$ are indistinguishable. It matters only for precision, and in the same direction as for excitation: $\gamma = 0.1$ accumulates false discoveries as the network grows, from FD-iR $\approx 0.4$ at 50 neurons to $\approx 0.9$ at 1000, whereas every $\gamma \geq 0.5$ stays flat around $0.1$ (Figure \ref{fig-ideal}B,top right). GLMCC is equally good here, with TP-iR $\approx 1$ and FD-iR close to $0$ throughout: for inhibition the covariance-based estimator is not penalised the way it is for excitation. ShinGLMCC, on the contrary, does not retrieve a single inhibitory interaction (TP-iR $=0$ at every size) and the few inhibitory detections it makes are all false (FD-iR $=1$); this holds in every regime of the ideal case and we do not repeat it below. For 10 EIs the picture is essentially unchanged. STS starts marginally below complete recovery on the smallest network (TP-iR between $0.9$ and $1$ at 50 neurons, the sparsest fits being the lowest) and is back at $1$ from 200 neurons on; GLMCC behaves the same way. Only $\gamma = 0.1$ loses precision with size, its FD-iR climbing from $\approx 0.1$ to $\approx 0.7$, while every other fit stays below $0.1$. At 20 EIs the common input finally affects the estimation, reducing the TP-eR rather than the FD-eR, and only for the sparsest graphs: $\gamma = 2.0$ falls from $\approx 1$ at 50 neurons to $\approx 0.2$ at 1000 and $\gamma = 1.5$ to $\approx 0.6$. The remaining fits are unexpectedly low on the 100-neuron network ($0.9$ for $\gamma = 0.5$, $0.6$ for $\gamma = 1.0$ and $0.76$ for GLMCC) but are back at $\approx 1$ from 200 neurons on. FD-iR stays below $0.2$ for every fit other than $\gamma = 0.1$, the single exception being $\gamma = 0.5$ on the largest network. Inhibition in the ideal case is therefore recovered almost perfectly by both STS and GLMCC, at any network size and any level of common input, provided $\gamma$ is neither too low, which costs precision, nor too high, which costs recall.

We summarise the simulations in tables that give, for each condition, the best-performing method. To compute such candidates, we chose to reject all the methods where the FD-eR was bigger than 20 \%, i.e., we decided to be conservative with respect to our estimation: we ensure that, out of all the estimated excitatory interactions, we would not get wrong estimations for more than 20\%. Among the remaining methods, we selected the one with the highest TP-eR and all the other methods that matched this value when rounded to two digits. If no method reached a TP-eR bigger than 50\%, no method was highlighted in the summarising table.

In Table \ref{table-rec-ideal}, STS models outperform in terms of ideal reconstruction condition when compared to GLMCC and ShinGLMCC. Depending on the setup, different $\gamma$ parameters better reconstruct the synaptic connectivity. Overall, the sparser the graph, the better the reconstruction is. 

\begin{table}
\caption{Best reconstruction for 90 minutes recordings}
\label{table-rec-ideal}
\begin{tabular}{|c|c|c|c|c|c|}
\hline
\diagbox{Condition}{Neurons} & 50 & 100 & 200 & 500 & 1000\\ \hline
3 EIs & $\text{STS}_{\gamma = 1.5, 2}$ & $\text{STS}_{\gamma = 1, 1.5}$ & $\text{STS}_{\gamma = .5, 1, 1.5}$ & $\text{STS}_{\gamma = 0.5, 1}$ & $\text{STS}_{\gamma = 0.5, 1}$ \\ \hline
10 EIs & $\text{STS}_{\gamma = 1.5}$ & $\text{STS}_{\gamma = 0.5}$ & $\text{STS}_{\gamma = 0.5}$ & - & - \\ \hline
20 EIs & - & - & $\text{STS}_{\gamma = 0.5}$ & - & - \\ \hline
\end{tabular}

\vspace{5pt}
{\footnotesize \textbf{Legend:} 
Summary table for ideal condition simulation. Each entry gives the best method for that condition (number of neurons and density condition). $\text{STS}_{\gamma = i}$ stands for the STS reconstruction for a given $i$ value of$\gamma$. When no method is printed, it means that no estimation method succeeded to get at the same time a FD-eR smaller than 20 \% and a TP-eR bigger than 50 \%. GLMCC and ShinGLMCC are never selected as best methods for reconstruction.}
\end{table}

\subsection{Partially hidden network - 15 minutes recording}
\label{section-res-lab}

\begin{figure}
    \centering
    \includegraphics[width=.95\textwidth]{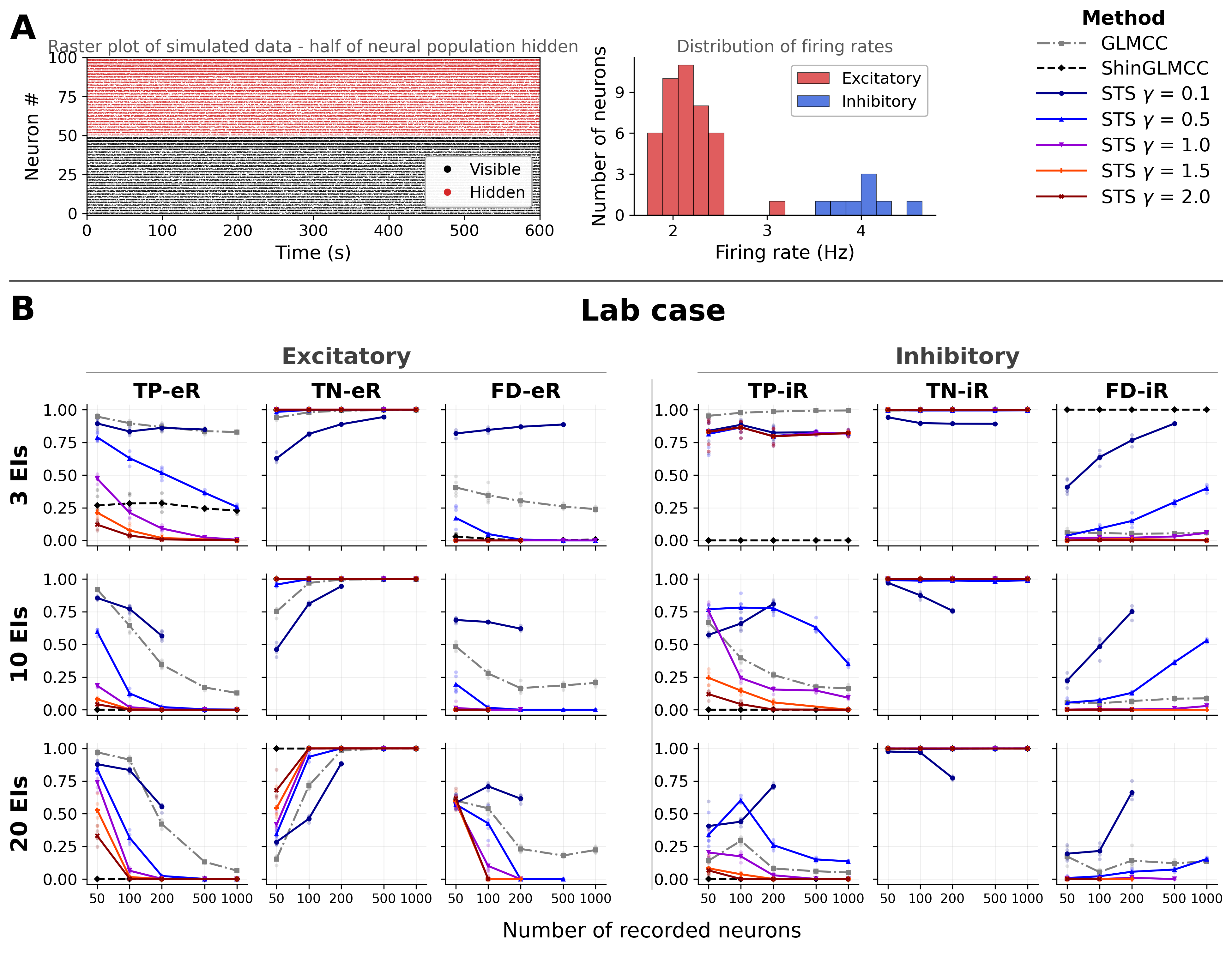}
    \caption{Monosynaptic assessment of a partially hidden network.\textbf{ A, top left}: Raster plot of a 100 neurons network simulation (only 50 are visible, in black). \textbf{A, top right}: distribution of the firing rates of excitatory (in red) and inhibitory (in blue) neurons. \textbf{B}: quality assessment of monosynaptic connectivity estimation in a partially hidden network. }
    \label{fig-lab}
\end{figure}

In the partially hidden network condition the same principles described above concerning TP-eR and FD-eR were applied. We hide 50 \% of the neurons for the reconstruction, and duplicate 10 \% of visible neurons (see Figure~\ref{fig-lab}). Such constraints are applied to mimic the fact that organoids are recorded on HD-MEAs, therefore not all neurons are visible, and some of them might be detected twice at different places. Simulation length corresponds to 15 minutes. The three connectivity levels are the same as in the ideal case. 

When half of the population is left unobserved, excitatory inference degrades sharply. At 3 EIs STS still reaches high recall, but only at low sparsity: $\gamma = 0.1$ holds TP-eR $\approx 0.9$ at every network size, at the price of a false discovery ratio that makes the reconstruction unusable (FD-eR between $0.8$ and $0.9$, Figure \ref{fig-lab}B,top left). Increasing the penalty trades recall for precision monotonically: $\gamma = 0.5$ goes from TP-eR $0.8$ with FD-eR $<0.2$ at 50 neurons to TP-eR $0.3$ with FD-eR $\approx 0$ at 1000, and $\gamma \geq 1.0$ collapses below $0.1$ already at 200 neurons. GLMCC has the best recall of all methods (TP-eR from $0.9$ down to $0.8$), but its FD-eR stays constantly above the $0.2$ threshold ($0.4$ at 50 neurons, $0.24$ at 1000). ShinGLMCC is the mirror image, precise (FD-eR $<0.1$) but detecting a small fraction of the synapses at any size (TP-eR $\approx 0.3$). The reconstruction is retained up to 200 neurons, always with $\gamma = 0.5$ (Table~\ref{table-rec-lab}). For 10 EIs only the smallest network survives. $\gamma = 0.1$ keeps TP-eR between $0.9$ and $0.6$ up to 200 neurons but with FD-eR $\approx 0.6$--$0.7$; $\gamma = 0.5$ recovers $0.6$ of the synapses at 50 neurons with FD-eR $<0.20$ and drops to $0.1$ at 100; higher $\gamma$ are already at zero. GLMCC starts at TP-eR $0.9$ with FD-eR $0.5$ and decays to $0.1$ with FD-eR $0.21$; between 200 and 500 neurons its FD-eR does fall below threshold ($0.16$--$0.19$), but it then recovers a third or less of the interactions. ShinGLMCC detects nothing at all (TP-eR $=0$). At 20 EIs the reconstruction fails everywhere. On the 50-neuron network every method sits at FD-eR $\approx 0.5$--$0.6$ even where recall is high (TP-eR $0.9$ for $\gamma = 0.1$ and $\gamma = 0.5$, $>0.9$ for GLMCC): with this much common input, shared drive is indistinguishable from monosynaptic excitation. Wherever precision does become acceptable, $\gamma \geq 1.0$ from 100 neurons on and GLMCC from 200 on, recall is poor (TP-eR $\leq 0.1$ and $\leq 0.4$ respectively). No condition in this regime passes the retention criterion (Table~\ref{table-rec-lab}).

Inhibition estimation is less affected by the hidden population compared to excitation. At 3 EIs GLMCC recovers it almost completely (TP-iR $>0.9$) with FD-iR around $0.1$, and STS is close behind: every $\gamma \geq 0.5$ holds TP-iR $\approx 0.8$--$0.9$ flat across all network sizes, so that, unlike for excitation, recall is not traded for precision. Precision again separates the fits, $\gamma = 0.1$ being unusable (FD-iR from $0.4$ to $0.9$) and $\gamma = 0.5$ degrading with size ($<0.1$ at 50 neurons to $0.4$ at 1000), while $\gamma \geq 1.0$ stays below $0.1$ everywhere. ShinGLMCC again retrieves no inhibitory interaction in any regime (TP-iR $=0$, FD-iR $=1$). For 10 EIs, $\gamma = 0.5$ is the best compromise, holding TP-iR $\approx 0.8$ up to 200 neurons with FD-iR $\leq 0.2$ before losing both recall and precision on the largest networks ($0.3$ and $0.5$ at 1000); $\gamma \geq 1.0$ remains precise (FD-iR $\approx 0$) but its recall falls to $0.1$--$0.2$ beyond 50 neurons, and $\gamma = 0.1$ reaches TP-iR $0.8$ at 200 neurons with FD-iR $0.8$. GLMCC keeps FD-iR at around $0.1$ throughout, but its recall decays from $0.7$ to $0.2$. At 20 EIs recall becomes the binding constraint for every method, while precision holds: $\gamma = 0.5$ peaks at TP-iR $0.6$ on 100 neurons with FD-iR $<0.1$ and settles around $0.1$--$0.3$ on larger networks with FD-iR $\leq 0.2$; GLMCC oscillates between $0.1$ and $0.3$ with FD-iR $\leq 0.2$; $\gamma = 0.1$ is the only fit reaching TP-iR $0.72$, at 200 neurons, and does so with FD-iR $0.7$.

\begin{table}
\caption{Best reconstruction for 15 minutes biologically plausible recordings}
\label{table-rec-lab}
\begin{tabular}{|c|c|c|c|c|c|}
\hline
\diagbox{Condition}{Neurons} & 50 & 100 & 200 & 500 & 1000 \\ \hline
3 EIs & $\text{STS}_{\gamma=0.5}$ & $\text{STS}_{\gamma=0.5}$ & $\text{STS}_{\gamma=0.5}$ & - & - \\ \hline
10 EIs & $\text{STS}_{\gamma=0.5}$ & - & - & - & - \\ \hline
20 EIs & - & - & - & - & - \\ \hline
\end{tabular}

\begin{tabular}{|c|c|c|c|c|c|}
\hline

\end{tabular}

  \vspace{5pt}
{\footnotesize \textbf{Legend:} Summary table for realistic condition simulation. The letters account for the best method selected as in Table \ref{table-rec-ideal}: $\text{STS}_{\gamma = i}$ for the STS (Hawkes) reconstruction for a given $i$ value of $\gamma$. If no method is present, all methods show either a FD-eR bigger than 20 \% or a TP-eR smaller than 50 \%. GLMCC and ShinGLMCC are never selected as best methods for reconstruction.}
\end{table}

Table \ref{table-rec-lab} shows that the reconstruction outcome is poorer when hiding the network and reducing the recording length. STS with an intermediate $\gamma$ (0.5) is the only method that can, for some specific setups, recover some structure of the network connectivity. 

\subsection{Calibrating $\gamma$}
\begin{figure}
\centering
\includegraphics[width=.99\textwidth]{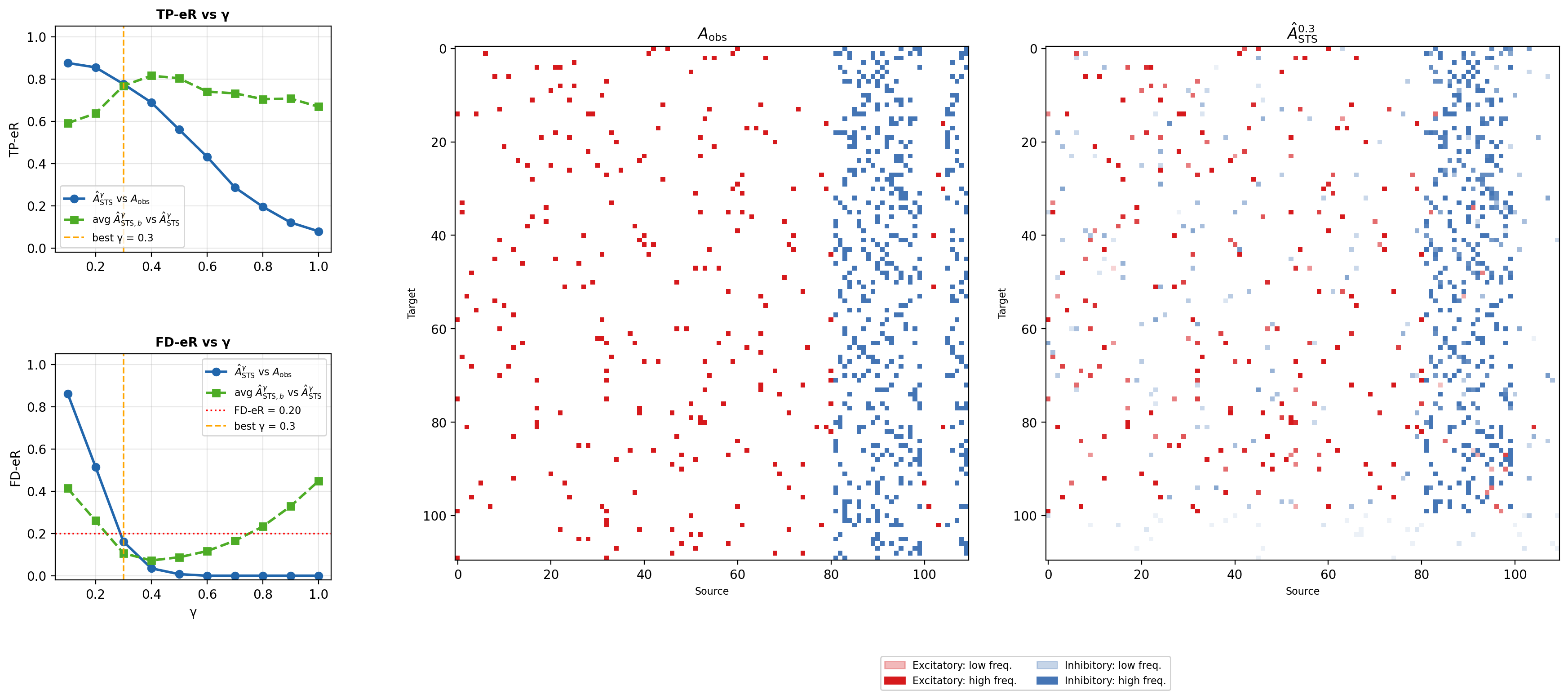}
\caption{
    \textbf{Gamma sweep calibration procedure.}
    \textbf{Left:} TP-eR (top) and FD-eR (bottom) as a function of $\gamma$, for the primary estimate $A_\text{STS}^\gamma$ evaluated against ground truth $A_{\text{obs}}$ (blue), and for the average bootstrap re-estimate $\hat{A}_{\text{STS},b}^\gamma$ evaluated against $\hat{A}_{\text{STS}}^\gamma$ (green). The red dotted line marks the $20\%$ FD-eR acceptance threshold; the orange dashed line indicates the selected $\gamma = 0.3$, corresponding to the smallest $\gamma$ for which the calibration FD-eR falls below $20\%$. \textbf{Right:} Connectivity matrices at $\gamma = 0.3$. Ground truth $A_{\text{obs}}$ (centre) and primary estimate $\hat{A}_{\text{STS}}^{0.3}$ (right). Red and blue entries denote excitatory and inhibitory connections respectively. In the estimated matrix, transparency has the same meaning of Figure \ref{fig:gamma-calib-scheme} - i.e., opaque entries are heavily detected in multiple bootstrap replicates, whereas light entries are more rarely detected.
}
\label{fig:calib}
\end{figure}

The benchmarking results demonstrate that the STS method consistently outperforms covariance-based methods in balancing sensitivity and precision. To find the ideal $\gamma$ that best reconstructs the network, we built a calibration procedure based on bootstrapping, that does not need any information on the ground-truth connectivity matrix, enabling the estimation of $\gamma$ in biological networks. We chose to test values of $\gamma$ from 0.1 to 1. Smaller values do not vary significantly the estimation. Higher values return highly sparse graphs, being not informative. To calibrate $\gamma$, we first run Hawkes estimation at a given $\gamma$. Next we use the estimated set of parameters to run $B=10$ simulations through Hawkes models. We can then compare the similarities and differences between the original connectivity matrix $A$, the estimated connectivity matrix $\hat{A}_{\text{STS}}^\gamma$ and the bootstrapped estimation of synthetic data $\hat{A}_{\text{STS},b}^\gamma$, given $b \in {1, \ldots, B}$. When $\gamma$ is small, $\hat{A}^*_{\text{STS}}$  contains information about the true connectivity matrix $A$ but also a non-negligible amount of noise. When replicated via bootstrapping, the estimator on synthetic data  $\hat{A}^*_{\text{STS},b}$ will not be consistent. The average FD-eR ($\overline{\text{FD-eR}}$) between $\hat{A}^*_{\text{STS}}$ and the multiple $\hat{A}^*_{\text{STS},b}$, will therefore be high, signalling a sub-optimal $\gamma$. We then choose to select the smallest $\gamma$ (that produces the richest and most informative connectivity graph) capable of keeping the error rate $\overline{\text{FD-eR}}$ below 0.2. Figure \ref{fig:calib} illustrates the procedure on a representative simulation. The left panels show TP-eR and FD-eR for two series: $\hat{A}_{\text{STS}}^\gamma$ evaluated against the ground truth $A_{\text{obs}}$ (blue), and the same metrics evaluated against $\hat{A}_{\text{STS},b}^\gamma$ (green, the calibration signal, averaged over $B$ simulations). As $\gamma$ increases, TP-eR computed against the true connectivity matrix decreases. This is consistent with the sparser network estimated at larger $\gamma$. In a similar fashion, FD-eR drops - less interactions detected are coherent with less errors detected in the estimation. When comparing the estimation against its bootstrapped version, we see that the TP-eR is fairly stable across all $\gamma$ values tested. However, when it comes to FD-eR, for low values of $\gamma$ it is considerably higher than 20 \% (noise affecting the first estimation, and propagating in the bootstrap). At the same time, for high values of $\gamma$ the FD-eR is high too: there exist less interactions detected overall, so even a lower number of errors leads to higher values of FD-eR. Interestingly, the two FD-eR curves are comparable around the selected $\gamma$. The bootstrapped FD-eR is comparable to the true FD-eR, and it can be therefore used as a proxy for targeting the best $\gamma$. On the right-hand side, we see the true connectivity matrix $A$, where the two neural populations, one excitatory and one inhibitory, are clearly recognisable, and the best estimation $\hat{A}_{\text{STS}}^{0.3}$, where most of the excitatory interactions are correctly represented. 

Interestingly, the estimated connectivity matrix $\hat{A}_{\text{STS}}^{0.3}$ displays a meaningful pattern when bootstrap frequency is encoded as transparency. Connections that are present in the ground truth $A_{\text{obs}}$ tend to be detected consistently across bootstrap replicates — they appear as fully opaque red or blue entries, indicating that simulations generated from $\hat{A}_{\text{STS}}^{0.3}$ reliably recover the same interactions. By contrast, spurious connections (pairs flagged in $\hat{A}_{\text{STS}}^{0.3}$ but absent from $A_{\text{obs}}$) tend to disappear or fluctuate across bootstrap replicates, appearing as faint, low-opacity entries in the matrix. This asymmetry reflects the underlying consistency criterion: true synaptic interactions leave a stable dynamical signature that persists across realisations of the generative model, whereas false positives arise from noise and are therefore not reproducible. The bootstrap frequency can thus be interpreted as a connection-level confidence score, quantifying how much trust to place in each individual entry of $\hat{A}_{\text{STS}}^{0.3}$: a fully opaque connection was recovered in all $B = 10$ bootstrap replicates and can be considered highly reliable, while a faint connection should be treated with caution regardless of its presence in the primary estimate. 

\section{STS application on real data}
\label{real data application}

\subsection{Organoids}
We used cerebral organoids derived from human induced pluripotent stem cells (hiPSCs) to assess STS efficacy. Neuronal identity in human brain organoids is shaped by the diffusion of morphogens, which, as in embryonic development in vivo, regulate progenitor cell proliferation, neuronal differentiation and, ultimately, the acquisition of specific regional identities. \cite{bertacchi2024fgf8} developed a method to reliably obtain two distinct classes of organoids. The first one is a dorsal-like organoid, with features that resemble the embryonic dorsal telencephalon (WNTi condition). The second one has more ventralised features, is obtained by the use of the morphogen FGF8, and shows a higher presence of inhibitory (GABAergic) activity (WNTi + FGF8 condition, hereafter referred to as FGF8 condition). We recorded brain organoids on Maxwell MaxOne HD-MEA (single-well chips), processed the raw signal, obtained the spike trains, and applied STS. We excluded from the analysis all recordings in which fewer than 20 units were detected. We further discarded recordings in which no value of $\gamma$ yielded at least 10 synaptic excitatory interactions. This threshold is dictated by the calibration criterion itself. The FD-eR is defined as the proportion of false discoveries among all detections, and is therefore weaker when few interactions are detected. Finally, we excluded recordings for which the mean FD-eR never fell below $20\%$ at any $\gamma$ in the sweep (no degree of sparsity produces a reconstruction whose dynamics, when used as a generative model, reproduce themselves). All three criteria were defined \textit{a priori} and applied uniformly, blind to the experimental condition. We report in Table~\ref{tab:exclusions} the number of recordings removed by each criterion in the WNTi and FGF8 groups, so that any differential loss between conditions can be assessed directly.

\begin{table}[h!]
\centering
\caption{Recordings excluded by each criterion. The three criteria were defined \textit{a priori} and applied uniformly, blind to the experimental condition.}
\label{tab:exclusions}
\begin{tabular}{lccc}
\hline
 & WNTi & FGF8 & Total \\
\hline
Recordings available                          & 17 & 17 & 34 \\
\hline
Fewer than 20 units detected                  &  1 &  4 &  5 \\
Fewer than 10 synaptic excitatory edges       &  1 &  1 &  2 \\
FD-eR never below 20\%                        &  0 &  2 &  2 \\
\hline
Total excluded                                &  2 &  7 &  9 \\
\textbf{Retained for analysis}                & \textbf{15} & \textbf{10} & \textbf{25} \\
\hline
\end{tabular}
\end{table}

\subsection{Activity assessment}

\subsubsection{Filtering noisy interactions }
\label{sec:results_tau}
To reduce the influence of noise, we implemented a downstream filtering of putative interactions to remove weak and unstable detections observed in $\hat{A}^{\gamma}_{\text{STS}}$. We chose to retain only the interactions that were re-detected in all $B$ bootstrapped simulations, in order to reduce noisy fluctuations of weak interactions likely driven by noise (details in Section \ref{sec:methods_tau}).

\subsubsection{ An example of connectivity reconstructions from WNTi and FGF8 organoid recordings}
\label{sec:example_reconstructions}
\begin{figure}
    \centering
    \begin{subfigure}[b]{0.98\textwidth}
        \centering
        \includegraphics[width=0.28\textwidth]{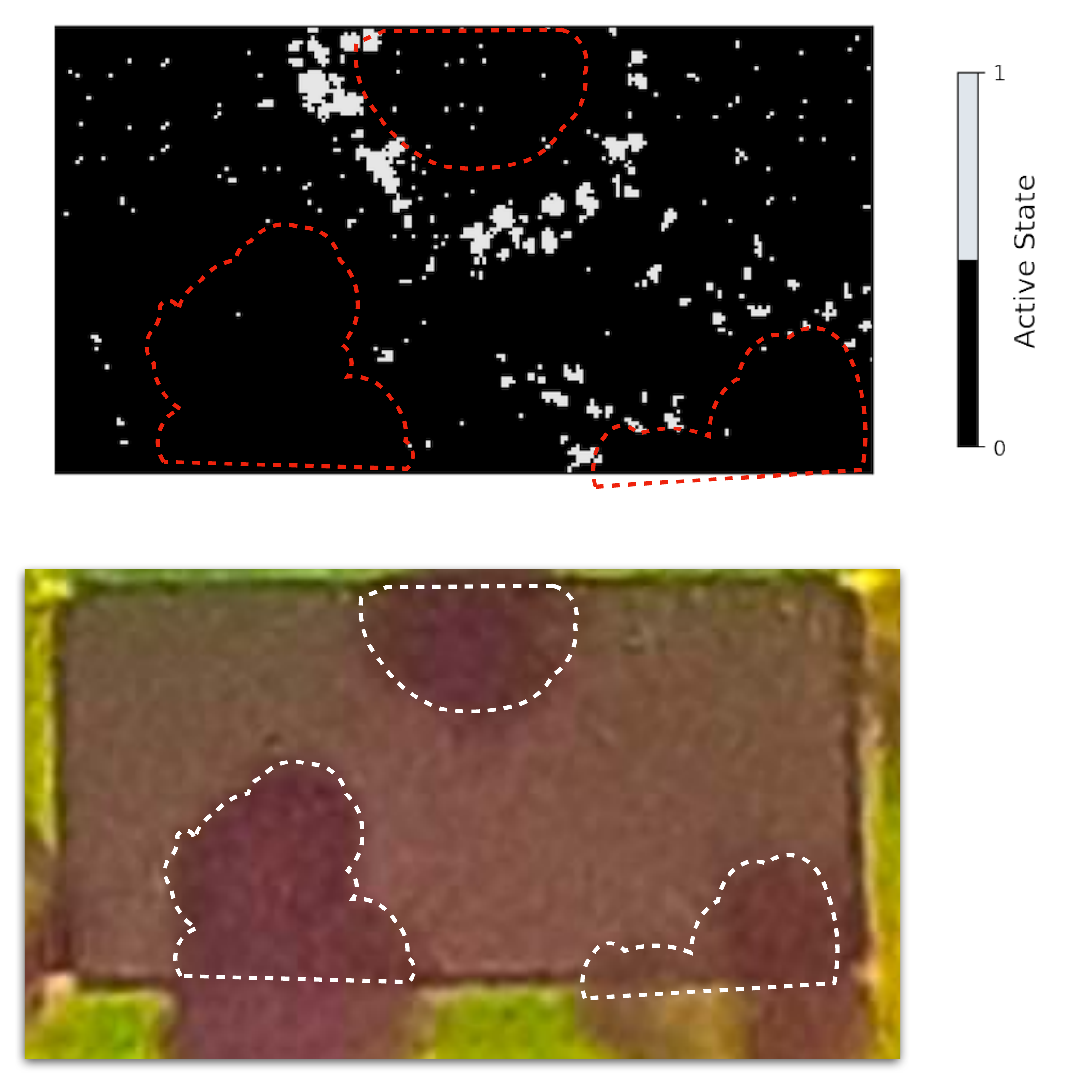}
        \includegraphics[width=0.70\textwidth]{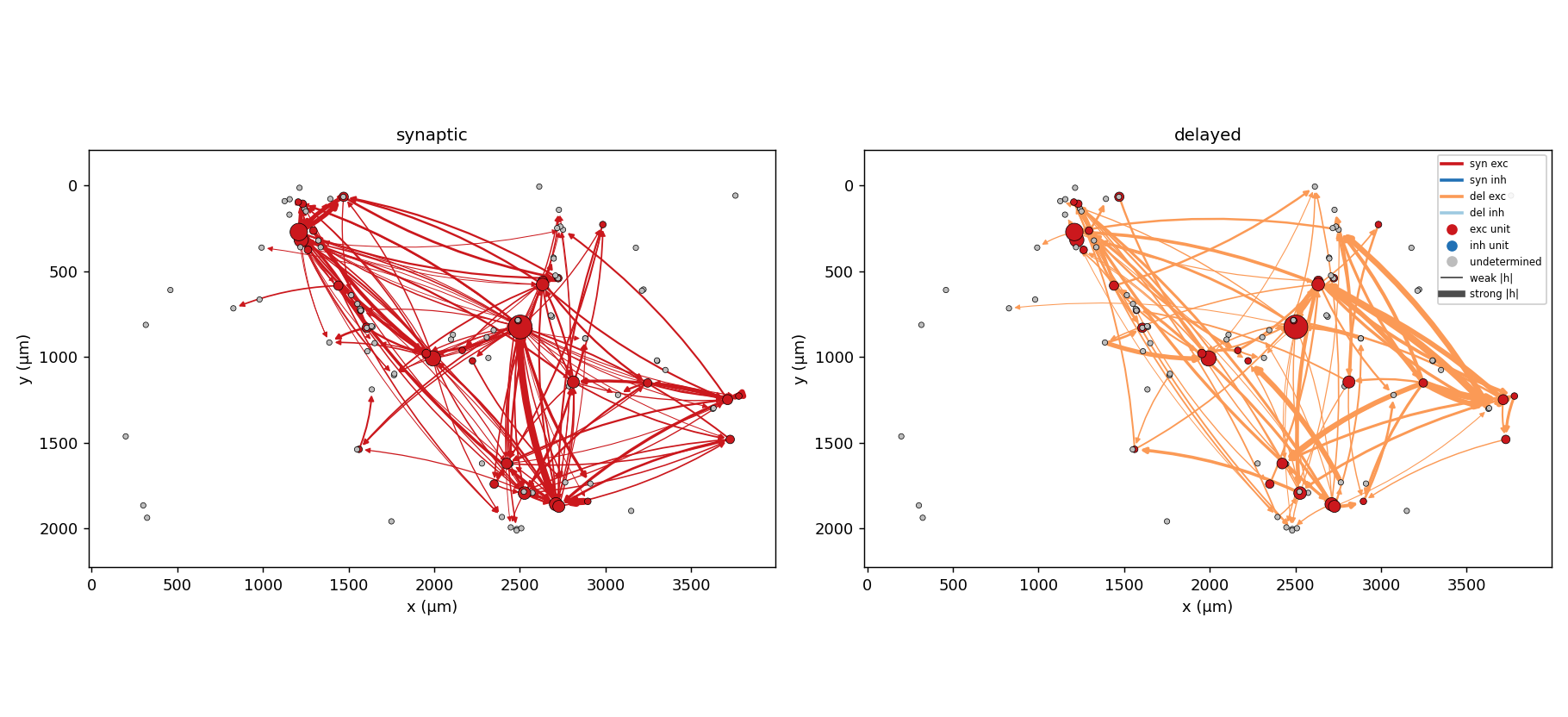}
        \caption{WNTi (dorsal-like) organoid, 115 units, $\gamma = 0.4$.}
        \label{fig:example_wnti}
    \end{subfigure}
    \par\medskip
    \begin{subfigure}[b]{0.98\textwidth}
        \centering
        \includegraphics[width=0.28\textwidth]{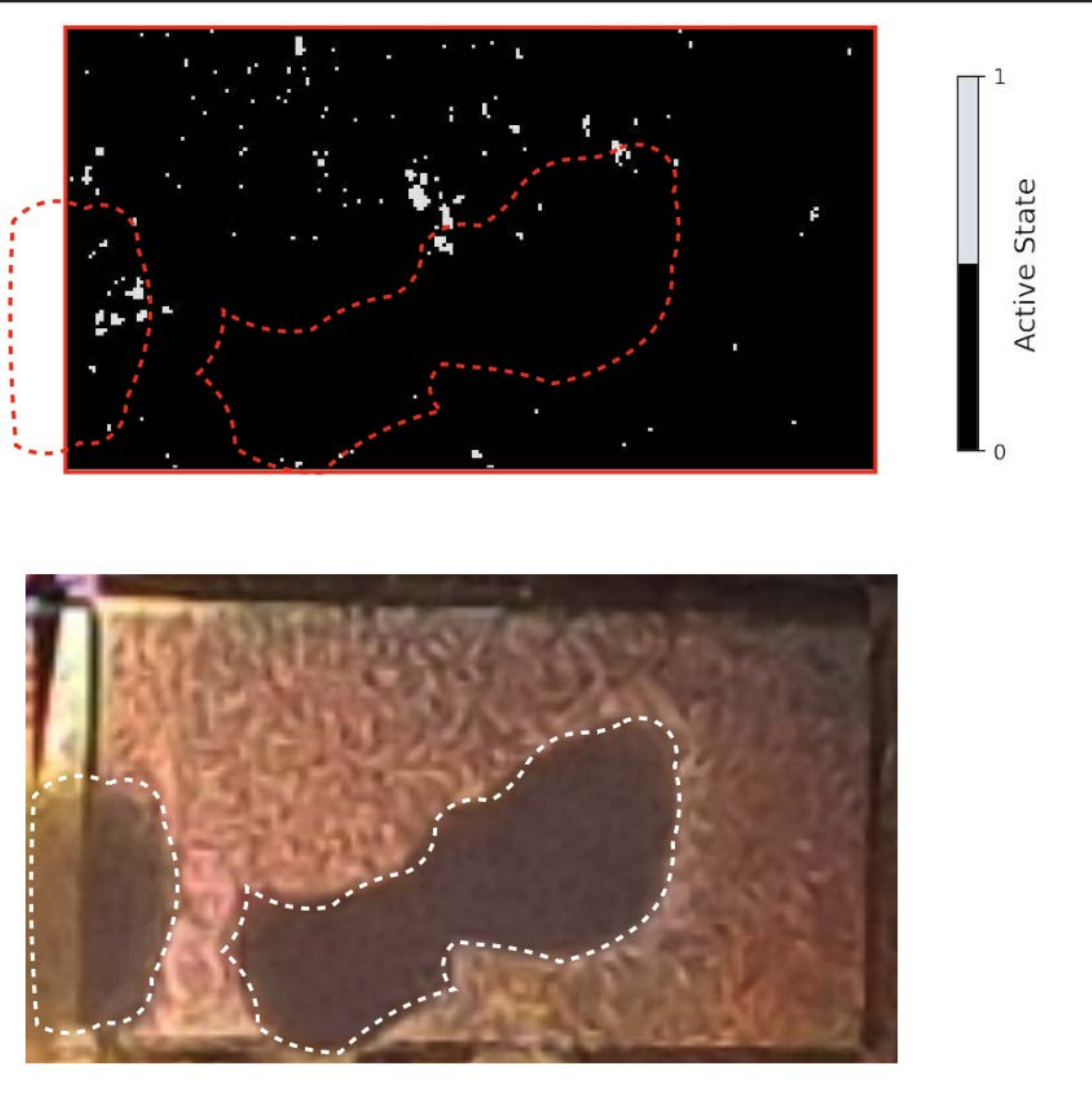}
        \includegraphics[width=0.70\textwidth]{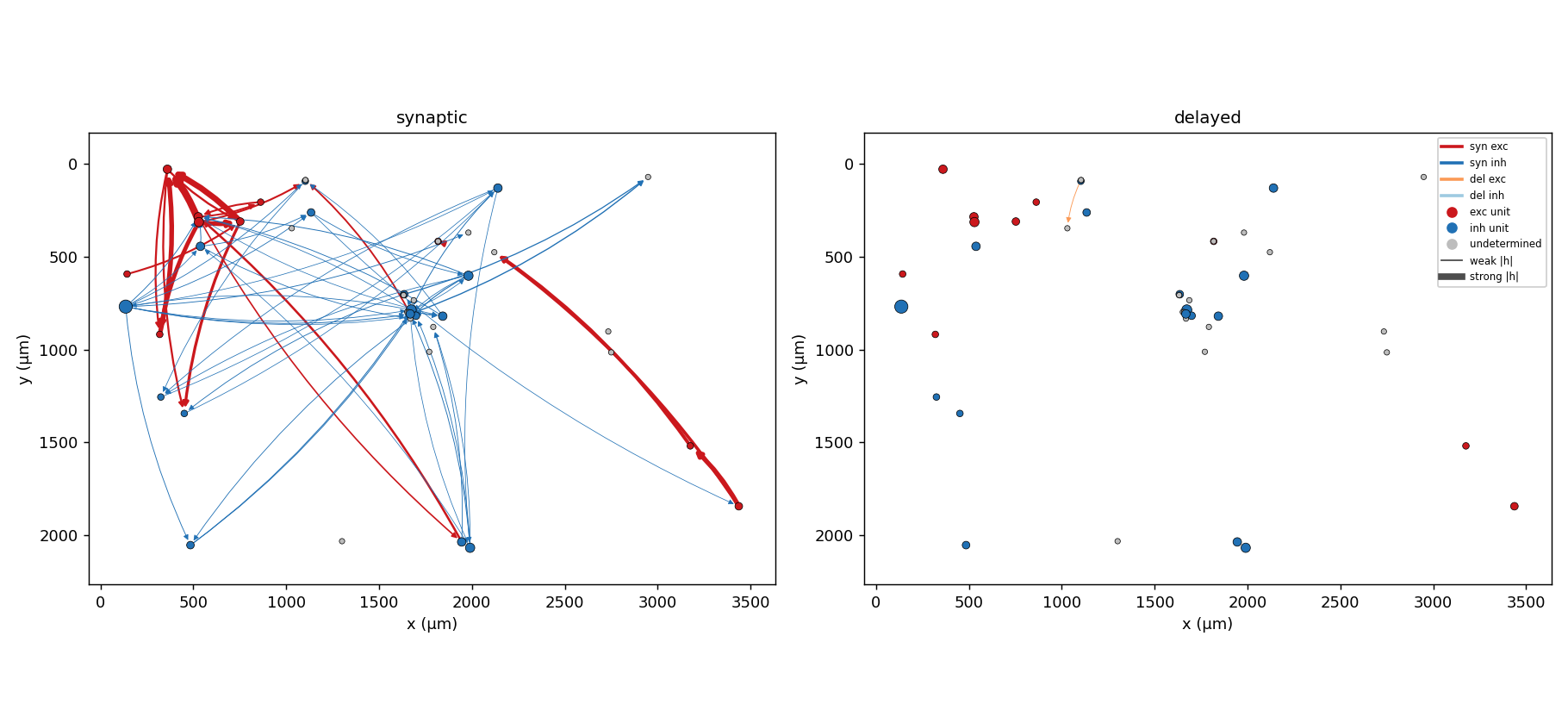}
        \caption{FGF8 (ventralised) organoid, 47 units, $\gamma = 0.1$.}
        \label{fig:example_fgf8}
    \end{subfigure}
    \caption{\textbf{Reconstructed connectivity of two representative organoids.}
    \textit{Left of each row:} the recording site. Top, the binary activity map of the HD-MEA, where a white pixel is an electrode classified as active during the activity scan and a black pixel an inactive one (edges of organoids represented in red); bottom, the corresponding image of the chip (edges of the organoids in white). Most active electrodes are found on the edges of the organoids. \textit{Right of each row:} the reconstructed network, each unit placed at its estimated position on the array; Arrows run from the source to the target neuron; the left panel shows the interactions classified as synaptic (non-zero interaction within the first \SI{4}{\milli\second}), the right panel those classified as delayed (Section~\ref{Hawkes+CC}). Edge colour encodes the category (red: synaptic excitatory; blue: synaptic inhibitory; orange: delayed excitatory; light blue: delayed inhibitory) and edge width the magnitude $|h|$ of the estimated kernel, scaled to the $95$th percentile of that recording. Node colour indicates the inferred identity (red: excitatory; blue: inhibitory; grey: undetermined) and node size the synaptic out-degree. \textbf{(a)}~Representative WNTi organoid: $186$ synaptic and $107$ delayed interactions, all excitatory, organised around a few hub units. \textbf{(b)}~Representative FGF8-treated organoid: $69$ synaptic interactions, of which $20$ excitatory and $49$ inhibitory, and a single delayed one.}
    \label{fig:example_networks}
\end{figure}

Figure~\ref{fig:example_networks} shows the reconstruction obtained for one representative recording of each condition, drawn on the coordinates of the recorded units. Arrows run from the source to the target unit; colour encodes the interaction category and width the magnitude $|h|$ of the estimated kernel over the window used to assign that category. Node size is the synaptic out-degree and node colour the inferred identity (more details in Section~\ref{sec-characterising neurons}). Both recordings lie close to the median of their condition in the fraction of excitatory units ($100\%$ against a WNTi median of $95\%$; $37\%$ against an FGF8 median of $38\%$), and they illustrate the difference that the population statistics quantify in the following sections. The WNTi organoid (115 units, $\gamma = 0.4$) shows a purely excitatory graph: all $186$ synaptic and all $107$ delayed connections are excitatory, and every classifiable neuron is labelled excitatory ($33$ units; the remaining $82$ are undetermined). The connections are organised around a few hub units, the largest of which sit in the centre of the array, linked by long-range connections. The FGF8-treated organoid (47 units, $\gamma = 0.1$) is dominated by inhibition: of its $69$ synaptic connections, $20$ are excitatory and $49$ inhibitory, and $17$ of its $27$ labelled units are inhibitory. Excitation is confined mostly to a small group of units in the upper-left corner of the array, whereas inhibition spans the whole recorded field and is emitted largely by a few inhibitory hubs. Its delayed graph is almost empty: a single delayed connection is recovered in all replicates.

\begin{figure}
    \centering
    \includegraphics[width=0.99\textwidth]{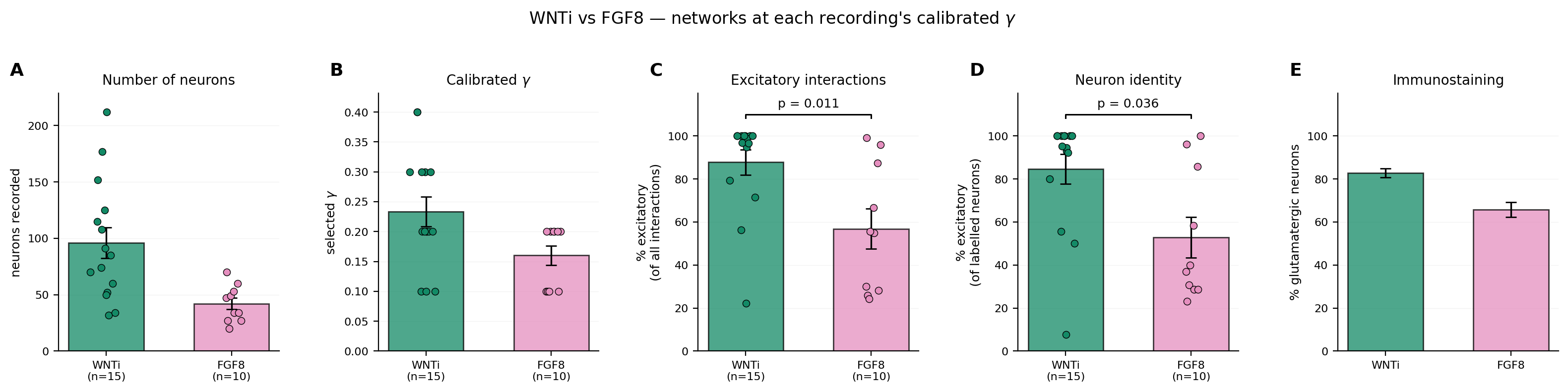}
    \caption{\textbf{Activity and connectivity of WNTi and FGF8 organoids.}
    WNTi is shown in green ($n = 15$ recordings) and FGF8 in pink ($n = 10$). Bars are the mean across recordings, error bars the standard error of the mean, and points the value of each recording. Every recording is reconstructed at its own calibrated $\gamma$. \textbf{(A)}~Number of spike-sorted units per recording. \textbf{(B)}~Sparsity parameter $\gamma$ selected by the bootstrap calibration, that is, the smallest value of the tested grid whose mean FD-eR on synaptic excitatory interactions does not exceed \SI{20}{\percent} and that yields at least 10 such interactions. \textbf{(C)}~Excitatory interactions, synaptic and delayed, as a percentage of all interactions retained in the recording; the inhibitory share is its complement. \textbf{(D)}~Excitatory units as a percentage of the labelled units, that is, of the units with at least one outgoing synaptic interaction. \textbf{(E)}~Percentage of glutamatergic neurons measured by immunostaining in the two conditions, reproduced from~\cite{bertacchi2024fgf8} for comparison. Two comparisons were tested, (C) and (D) (two-sided Mann--Whitney on the per-recording values, Bonferroni corrected over $m = 2$); the corrected $p$-values are shown. Panels (A) and (B) are descriptive and were not tested.}
    \label{fig:final-res}
\end{figure}

\subsubsection{WNTi recordings yield larger networks}
\label{sec:n_neurons}
Across the recordings retained for analysis, WNTi organoids yielded on average more than twice as many spike-sorted units as FGF8 organoids ($95.8 \pm 52.8$ against $42.1 \pm 16.2$, mean $\pm$ SD; medians $85$ and $40.5$; Figure~\ref{fig:final-res}A). Nine of the 15 WNTi recordings are larger than the largest FGF8 one ($70$ units). These results are consistent with the ones presented in \cite{bertacchi2024fgf8}, where a higher number of electrodes was active in WNTi cultures.

\subsubsection{The calibrated sparsity is similar across conditions}
\label{sec:gamma}
Because every quantity derived from the reconstruction depends on the sparsity of the estimated graph, we checked the values of $\gamma$ returned by the calibration in the two conditions. They are similar: $0.23 \pm 0.10$ in WNTi and $0.16 \pm 0.05$ in FGF8, with the same median of $0.2$ (Figure~\ref{fig:final-res}B). The two distributions are not identical, however: no FGF8 recording calibrated above $0.2$, whereas $6$ of the $15$ WNTi recordings did ($0.3$--$0.4$). Most recordings of both conditions were therefore reconstructed at the same sparsity, and the comparisons that follow are made between reconstructions of broadly similar sparsity.

\subsubsection{Network representation based on outgoing interactions}
\label{sec:outgoing_maps}
\begin{figure}
\centering
\includegraphics[width=0.9\textwidth]{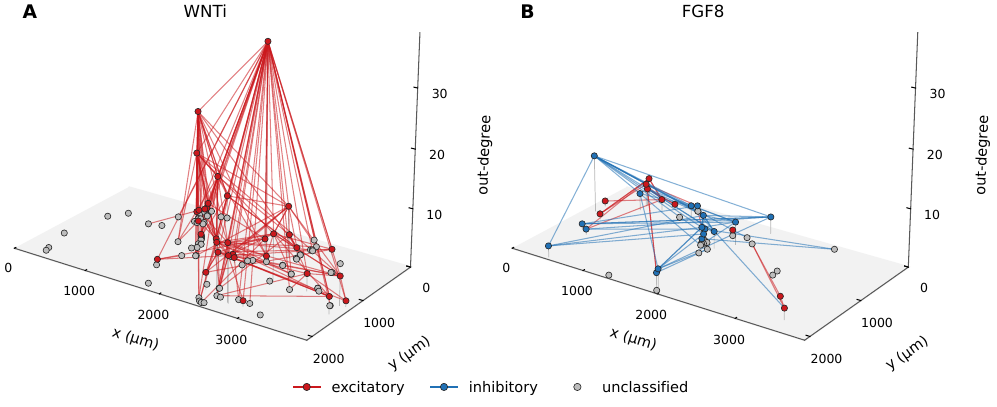}
\caption{Reconstructed networks of Figure~\ref{fig:example_networks} with synaptic out-degree as the vertical coordinate. The horizontal coordinates are the positions of the units on the MEA (\si{\micro\metre}); the height of each unit is the number of synaptic interactions it projects out. Units are coloured by identity (Section~\ref{sec:methods_characterisation}): excitatory (red), inhibitory (blue) or undetermined (grey). Edges are synaptic interactions, excitatory (red) or inhibitory (blue); line
width encodes the magnitude of interactions. \textbf{Left}: WNTi organoid; two excitatory units project to a large part of the network. \textbf{Right}: FGF8 organoid; the network is sparser, and the most connected unit is inhibitory.}
\label{fig:graphs-by-out}
\end{figure}

The overall network architecture and connectivity complexity can also be visualized in 3D graphs by representing the number of outgoing connections per neuron along an axis, providing a clearer picture of the network's connectivity "hierarchy". In Figure~\ref{fig:graphs-by-out}, the networks of Figure~\ref{fig:example_networks} are redrawn with a vertical axis that encodes the synaptic out-degree of each unit, that is, the number of outgoing synaptic interactions. Units with many outgoing synaptic interactions, which we refer to as projecting hubs, stand out above the rest of the network. In the WNTi organoid, two excitatory units project to a large part of the recorded network, whereas in the FGF8 organoid the network is sparser and the most connected unit is inhibitory.

\subsubsection{FGF8 organoids devote a larger share of their connectivity to inhibition}
\label{sec:interaction_composition}
We next compared the sign composition of the reconstructed connectivity, expressing the excitatory interactions of each recording as a percentage of all the interactions retained (Figure~\ref{fig:final-res}C). Normalisation removes the dependence on network size and asks whether the two conditions differ in the kind of connectivity they build rather than in how much of it is detected. Synaptic and delayed interactions were pooled, because the question concerns the sign of the connectivity rather than its latency; since the inhibitory share is the complement of the excitatory one, a single comparison covers both. Excitatory interactions make up $87.8 \pm 22.4\%$ of the connectivity of WNTi organoids against $56.9 \pm 29.7\%$ in FGF8 ($p = 0.011$, Bonferroni corrected over $m = 2$; $p = 0.0055$ uncorrected). Inhibition thus accounts for $12.2\%$ of the retained connectivity in WNTi and for $43.1\%$ in FGF8, more than three times as much.

\subsubsection{Characterising neurons by their outgoing interactions}
\label{sec-characterising neurons}
Neurons were characterised by their outgoing synaptic interactions as excitatory, inhibitory or unclassified. If most of the outgoing synaptic interactions of a neuron are excitatory, that neuron is identified as excitatory; if most are inhibitory, it is identified as inhibitory; if it has no outgoing synaptic interaction, it remains unclassified (more details in Section~\ref{sec:methods_characterisation}). Excitatory neurons make up $84.6 \pm 26.7\%$ of the labelled units in WNTi against $52.8 \pm 30.1\%$ in FGF8 ($p = 0.036$, Bonferroni corrected over $m = 2$; $p = 0.018$ uncorrected; Figure~\ref{fig:final-res}D). The shift has the same sign as the composition result of Section~\ref{sec:interaction_composition} and as the immunostaining of~\cite{bertacchi2024fgf8}, where glutamatergic neurons were $82.8 \pm 2.1 \%$ of the WNTi population against $65.8 \pm 3.5 \%$ of the FGF8 population (Figure~\ref{fig:final-res}E). In WNTi the two measures agree closely ($84.6\%$ against $83\%$); in FGF8 the reconstruction shows a larger shift than the immunostaining ($52.8\%$ against $66\%$). Immunostaining determines the localization and expression of target antigens within cells using specific antibodies, such as antibodies against glutamate or GABA, whereas the reconstruction labels a subset of neurons. We can identify as excitatory or inhibitory only the units that emit at least one synaptic interaction recovered in all replicates, i.e.,  $23\%$ of all recorded units in WNTi and $35\%$ in FGF8, a subset biased towards well-isolated, strongly coupled units. 

\subsection{Pharmacological validation: GABA\textsubscript{A} blockade}
\label{sec:bicuculline}
\begin{figure}
\centering
\includegraphics[width = 0.9\textwidth]{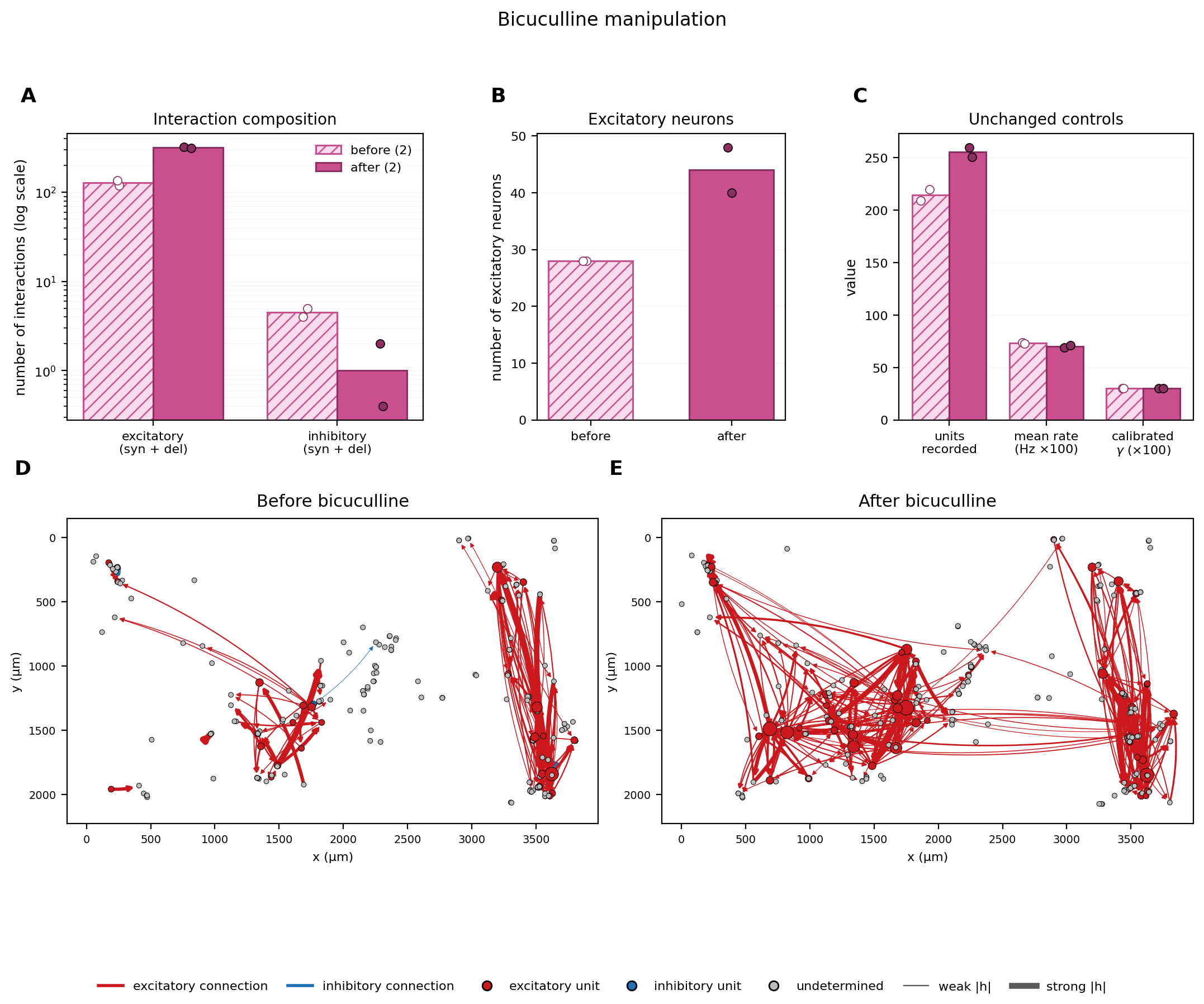}
\caption{\textbf{GABA\textsubscript{A} blockade shifts the reconstructed network towards excitation.} One FGF8 culture recorded twice at baseline and twice after bath application of \SI{10}{\micro\Molar} bicuculline. In \textbf{(A--C)} bars are the condition mean and points the two individual recordings, each scored at its own calibrated penalty, which selected $\gamma^\ast = 0.3$ in all four. \textbf{(A)}~Total count of excitatory (synaptic\,+\,delayed) and inhibitory (synaptic\,+\,delayed) interactions on a log scale: excitatory interactions increase $2.5\times$ while inhibitory interactions collapse. \textbf{(B)}~Number of neurons classified as excitatory from their outgoing synaptic connections, rising from $28$ to $44$. \textbf{(C)}~Controls: the number of recorded units, the mean firing rate and the calibrated $\gamma$ are unaffected. \textbf{(D,\,E)}~One representative recording per condition: \textbf{(D)}~baseline, \textbf{(E)}~after bicuculline. Arrows run from pre- to post-synaptic unit and show both synaptic and delayed interactions; red is excitatory, blue inhibitory,  arrow width represents the absolute kernel mass. Nodes are coloured by the identity inferred from outgoing synaptic connections (red excitatory, blue inhibitory, grey undetermined) and sized by synaptic out-degree.}
\label{fig:bicuculline}
\end{figure}

To test whether the reconstructed excitation--inhibition balance responds to a manipulation that limits inhibitory contribution, one FGF8 culture was recorded twice at baseline and twice after bath application of bicuculline (\SI{10}{\micro\Molar}; Section~\ref{sec:methods-bic}), a competitive GABA\textsubscript{A} antagonist. The bootstrap procedure selected the same penalty, $\gamma^\ast = 0.3$, in all four recordings, so the comparison is not confounded by the calibration (Figure~\ref{fig:bicuculline}C).

Blocking inhibition substantially increased the excitatory side of the reconstruction while essentially eliminating the inhibitory side. Excitatory interactions (synaptic and delayed combined) rose from $128$ to $319$ on average ($2.5\times$), whereas inhibitory interactions fell from $4.5$ to $1$ on average (Figure~\ref{fig:bicuculline}A). Concurrently, the number of neurons classified as excitatory from their outgoing synaptic connections rose from $28$ to $44$, while inhibitory neurons fell from $4$ to $1$ (Figure~\ref{fig:bicuculline}B, the drop in inhibitory neurons is not shown). The same reorganisation is visible directly in the two example networks of Figure~\ref{fig:bicuculline}D,E. The number of recorded units was comparable ($215$ to $256$) and the mean firing rate was unchanged (\SI{0.73}{\hertz} to \SI{0.70}{\hertz}; Figure~\ref{fig:bicuculline}C). The shift is therefore in the interaction structure rather than in the amount of activity: a comparable spiking pattern is now explained by a network in which excitatory coupling dominates almost completely. This is a single culture with two recordings per condition, so no statistics are reported and the effect should be read as indicative.

\section{Discussion}
\label{sec:discussion}
\noindent
We benchmarked STS against two covariance-based estimators (GLMCC, ShinGLMCC) on simulated networks spanning $50$ to $1000$ neurons, three levels of connectivity density and two recording regimes, and then applied it to HD-MEA recordings of human brain organoids. In the ideal case scenario (long recording, all neurons visible), STS recovers excitatory synapses with a false discovery rate well below that of both alternatives at every network size; GLMCC achieves higher TP-eR (see Equation \ref{eq::TPR}) at the cost of elevated FDR-eR (Equation \ref{eq::FDR}), whereas ShinGLMCC suppresses false positives but with low TP-eR. Inhibition is an easier problem: STS and GLMCC both recover nearly all inhibitory connections across every regime, while ShinGLMCC retrieves none at all. Reducing by half the observed population and shortening the recording from 90 to 15 minutes degrades the excitatory reconstruction sharply, and beyond a few hundred neurons with dense common input no method we tested returns a usable graph. Applied to organoids, the method separates the two culture conditions by the excitation--inhibition balance of their synaptic graphs in the direction predicted by their developmental identity. In a single culture of FGF8 treated organoids, it detects the reorganisation produced by a GABA\textsubscript{A} antagonist.

\subsection{Comparison with existing methods}
Several studies have investigated connectivity and network organisation in 3D human brain organoids from electrophysiological recordings. Most of them, however, quantify pairwise co-activation over windows of tens of milliseconds or longer, which mix monosynaptic, polysynaptic and common-input effects. \citet{alam2025human}, for instance, define functional connectivity as the mutual information between the binarised (spike/no spike) activity of pairs of electrodes, computed using Shannon entropy principle \citep{shannon1948mathematical} in 100~ms windows. Mutual information is symmetric, so the resulting graph is undirected: it shows that two electrodes share information, but not which one drives the other. The entropies also depend on how often each electrode fires, so the measure depends on firing rate.

The spike time tiling coefficient (STTC) \citep{cutts2014detecting} was designed to avoid this rate dependence. It compares the fraction of spikes of one neuron that fall within $\pm\Delta t$ of a spike of the other with the fraction of the recording that lies within $\pm\Delta t$ of the other neuron's spikes, that is, with the coincidences expected by chance, which makes it largely insensitive to firing rate. In organoid recordings, STTC has been computed between spike-sorted units with $\Delta t = 20$~ms \citep{sharf2022functional} and between electrodes with $\Delta t = 10$, $25$ or $50$~ms \citep{sit2024mea}, windows that still span monosynaptic and polysynaptic timescales. STTC itself is symmetric; \citet{sharf2022functional} assigned a direction to each edge from the spike-latency distribution of the pair, but in both studies the edges carry a correlation-based weight, with no excitatory or inhibitory label. Indeed, negative values of STTC can potentially measure anticorrelation, but this possibility is not directly investigated in \citet{cutts2014detecting}. 

\citet{schroter2022functional} inferred connections between units in organoid slices from significant cross-correlogram peaks (1~ms bins, lags up to $\pm 50$~ms) and directed information flow from transfer entropy (TE) computed over several timescales. TE is directed but non-negative, and therefore does not distinguish excitation from inhibition.

These studies are important steps towards spatially resolved maps of neuronal interactions in organoids. The interactions they infer, however, remain functional: none of them separates excitatory from inhibitory interactions, two of the approaches are undirected, and two are defined between electrodes rather than neurons.

The accuracy of such measures for synaptic detection has been assessed on ground-truth data. \citet{kobayashi2019reconstructing} show how on a simulated network GLMCC outperforms classical cross-correlogram metric. \citet{donner2024ensemble} benchmarked six methods, including a directed variant of STTC (dSTTC), TE and GLMCC, on simulated networks and on HD-MEA recordings combined with patch clamp. GLMCC was the best-performing single method in simulation.

We therefore benchmarked STS against GLMCC and ShinGLMCC, which, like STS, return directed and signed connectivity matrices. Mutual information, STTC and TE do not. Testing them against the simulated ground truth would require additional choices (a threshold, a sign rule, a lag window) that are not part of the methods themselves. In our work we showed how STS matched or exceeded GLMCC. At the same time, GLMCC outperformed conventional cross-correlogram analysis, dSTTC and TE on simulated ground truth \citep{kobayashi2019reconstructing,donner2024ensemble}. STS can therefore be expected to compare favourably with these approaches for synaptic detection, although rankings from different benchmarks are not strictly transitive and a direct comparison on common ground truth remains to be done. Beyond detection accuracy, STS differs from the co-activation measures above in returning directed, signed interactions between individual neurons with an estimated strength, and from GLMCC in modelling each neuron's firing as a function of all recorded neurons and in providing two orders of interactions based on temporal properties, namely synapse-like and delayed effects.

\subsection{Spotting biological features with spike trains}
\label{sec:disc_spiketrains}
By using temporal series of spike times and a set of electrode coordinates, the procedure returns a directed graph of interactions between the recorded units; it separates those interactions by latency, distinguishing the fast, temporally concentrated coupling compatible with a monosynaptic contact from the slower interactions that a polysynaptic or shared-drive pathway produces; it assigns each unit a putative identity, excitatory or inhibitory, allowing to determine the E/I balance or unbalance of a given recorded culture; it attaches to every interaction an estimated magnitude, which orders connections by strength within a recording; and it attaches to every connection a confidence, the frequency with which the bootstrap replicates re-detect it. None of this requires morphology, immunostaining, genetic labelling or a stimulation protocol.

The reconstruction is also capable of following network modifications given by pharmacological intervention. Blocking GABA\textsubscript{A} receptors increased the excitatory side of the reconstructed graph and almost silenced inhibitory interactions, while the number of recorded units, the firing rate and the calibrated penalty were unaffected (Section~\ref{sec:bicuculline}). The external manipulation of E/I balance is correctly grasped in the estimated connectivity graphs.

Two properties make STS usable without expert supervision. The first is that it has no parameter the user must set: the sparsity $\gamma$ is chosen by the data through the bootstrap, and it adapts strongly to the recording at hand, scaling with the amount of evidence available. The second is that the procedure is conservative by construction. The calibration accepts a reconstruction only when some $\gamma$ on the grid brings the estimated false discovery rate below the tolerated level; when the data are too sparse or too noisy for that, no network is returned and the recording is set aside rather than reported. 

\subsection{Estimating the whole network at once}
\label{sec:disc_multivariate}
The advantage STS holds over pairwise covariance estimators in our benchmarks is the expected one, and its origin is structural: fitting every unit against all the others allows a correlation that is explained by a third recorded neuron to be attributed to that neuron rather than to a direct connection. The advantage is real but bounded, and the bound is set by what remains unobserved. Hiding half the population limits the variables that make the multivariate argument work, and the excitatory reconstruction degrades accordingly; with twenty external inputs per neuron, shared drive becomes hard to distinguish from monosynaptic excitation for every method we tested, at every network size.

\subsection{On the preference for the false discovery rate}
\label{sec:disc_fder}
\citet{kobayashi2019reconstructing} evaluated GLMCC with a criterion that includes the true negatives: they chose the significance level that maximises the Matthews correlation coefficient (MCC), which combines the true negatives with the other three outcomes. In principle, the true negative rate is a valid criterion, since TN-eR is the probability that an absent connection is correctly left out, the natural counterpart of TP-eR. Its value, however, is distorted by network size. With a fixed in-degree rule that builds connectivity, absent connections soon dominate. By fixing FD-eR, the TN-eR will tend to 1 as network size increases (see Figure \ref{fig:inflation-fdr}). Differently from this approach, we favour the experimenter's point of view. An experimenter detects the network that a method reports, and every reported connection carries a claim on which a biological interpretation may rely. The relevant quantity is then the proportion of the reported network that is not real, which is what FD-eR measures. That is why we compare methods on FD-eR rather than TN-eR.

\subsection{Covariance-based methods deserve a more careful reading}
\label{sec:disc_covariance}
Our benchmarking shows that GLMCC produces an elevated FD-eR across essentially all the conditions we tested, and that ShinGLMCC suppresses false positives at the cost of near-total loss of sensitivity. Two features of this class of models nevertheless deserve emphasis. The first is computational. Because they operate on one pair of neurons at a time, pairs can be processed independently and the problem parallelises without communication, whereas a multivariate Hawkes fit couples every unit to every other and its cost grows accordingly (Supplementary~\ref{sec:supp_cost}). For the network sizes to which connectivity inference is applied, this is not a detail. 

The second is more interesting scientifically. GLMCC recovers a non-trivial fraction of the true connectivity while looking only at pairs, with no representation of the remaining network --- in the ideal case its TP-eR is close to perfect, and on inhibition it matches STS. This is surprising, given that the entire motivation for multivariate approaches is that pairwise correlations confound direct connections with common input and indirect paths. Understanding why pairwise estimation remains informative --- under what conditions on network density, in-degree distribution and firing statistics the confounding contribution to the cross-correlogram stays small relative to the monosynaptic one --- is a question worth posing formally. Our simulations indicate that the answer depends at least in part on the amount of unobserved common input, since GLMCC's FD-eR degrades sharply as that increases.

This question connects to an older literature on the interpretation of spike coincidences. Methods for detecting excess synchrony \citep{grun2009data} face a structurally similar problem: a coincidence count above chance establishes that two spike trains are not independent, but not why. The monosynaptic interpretation requires additional structure --- a short, asymmetric, temporally concentrated peak. Point-process models of the kind used here can be read as a principled way of imposing that structure, moving the question from whether two trains covary to what kind of interaction would have produced the covariation observed.

\subsection{Limitations}
\label{sec:limitations}

Despite realistic conditions obtained in synthetic data (Figure \ref{fig:supp-rates}), connectivity could not be reconstructed in most of the configurations we simulated under realistic constraints: in the lab case, no method met the retention criterion in 11 of the 15 configurations (Table~\ref{table-rec-lab}), and none did at the densest connectivity (20 EIs), whatever the network size. Electrophysiological evidence however suggests that interactions in brain organoids are likely to be sparse and depending on spatial features \citep{schroter2022functional}. Recorded neurons are likely to receive less common input from unrecorded ones than in a randomly connected network (the case of simulated data). Nonetheless, the bias is present in any case: our simulations show how strongly common input degrades the reconstruction. Separating the interactions within the recorded network from the influence of the unrecorded network active in the background therefore remains a major challenge for reconstructing organoid connectivity.

The organoid recordings also differ from the simulations in firing rate, recording length and dynamical regime, which limits how directly the benchmark results transfer to them. Units fire at 0.7\,Hz on average in the culture of Section~\ref{sec:bicuculline}, against 0.8--2.5\,Hz in simulation; recordings last 5\,min, against 15\,min in the lab case; and organoid activity is typically organised in network bursts \citep{trujillo2019complex}, whereas the simulated activity is stationary and asynchronous. Together, the lower rates and shorter recordings reduce the number of spikes per unit. On top of that, network bursts introduce fluctuations of activity shared across units, which a 20ms interaction kernels cannot grasp. These fluctuations could be estimated by longer kernels, at the cost of computational efficiency. Still, via bootstrapping STS provides a confidence interval on each detected interaction: by choosing the edges that are detected in all 10 simulations, we restrict the connectivity estimation to strong and stable interactions, that likely underlie true synaptic connectivity.

STS is also computationally more demanding than covariance-based methods. GLMCC and ShinGLMCC fit each pair of neurons once and independently, whereas STS fits a multivariate model for every value of $\gamma$ in the sweep, repeats each fit on every bootstrap replicate (up to 110 fits per recording) and filters the detected interactions with cross-correlograms. On the largest simulated networks, the densest fits ($\gamma = 0.1$) were not run for every realisation because of their computational cost. Computational cost therefore limits the method's applicability to recordings with large numbers of spikes, whether due to a high count of neurons, long recording times, high firing rates, or a combination of these factors. STS is also unlikely to run online in feedback loop protocols that are often used for biocomputational purposes. 

Concerning timescales, we labelled as synaptic the interactions that act within 0--4~ms of the presynaptic spike. This window is realistic for neighbouring neurons (in our simulations every synapse has a 2~ms delay, so direct effects start within it by construction), but organoids extend over several millimetres, and the sensing area of the MaxOne HD-MEA alone measures $3.85 \times 2.10$~mm$^2$. With axonal conduction velocities of about 0.4--0.6~mm/ms \citep[Fig.~5I]{bertacchi2024fgf8}, an action potential travels only 1.6--2.4~mm in 4~ms, so a direct connection between distant neurons can act after more than 4~ms. Delayed interactions should therefore be interpreted with care. They may reflect indirect pathways, through polysynaptic chains or unrecorded neurons, but not necessarily: they may also be direct connections between distant neurons.

Finally, the calibration criterion is built on excitatory synaptic interactions only: $\gamma$ is chosen to keep the estimated FD-eR at or below 20\%, and nothing constrains the FD-iR. On organoid data, the inhibitory share of the reconstruction nonetheless differs between conditions in the direction predicted by their developmental identity and by immunostaining (Section~\ref{sec:interaction_composition}), but its accuracy is not directly controlled.

\subsection*{Outlook}
\label{sec:disc_outlook}

In the method presented above, we show how from spike trains alone, we can reconstruct the full directed, weighted synaptic architecture of a network. The reconstruction we describe turns a passive recording into a labelled, weighted, directed graph with a confidence attached to every edge, obtained without perturbing the biological culture and without any information beyond spike times. The procedure is also self-calibrated: the sparsity $\gamma$ is chosen from the data by a parametric bootstrap that never uses the ground truth, and the same bootstrap measures, for every edge, the fraction of replicates that re-detect it. STS can therefore tell, to a large extent, when it does not know. When the data are too sparse or too noisy to keep the estimated false discovery rate below the tolerated level, no network is returned; within a returned network, edges that the replicates do not consistently re-detect are flagged and can be discarded. For developmental and disease models this makes connectivity a measurable phenotype on the same culture over time and under pharmacological control. For biocomputing, where the substrate is a living network whose internal organisation is normally opaque, it offers a non-destructive readout of the structure that the computation actually runs on, and a way to verify that an intervention changed that structure in the intended direction. The principal limitation of STS is the one the benchmarks make explicit: reliable reconstruction requires that a sufficient fraction of the interacting population is observed for enough time. As electrode densities increase and 3D HD-MEAs mature, a higher percentage of neurons will be recorded simultaneously in brain organoids, suggesting different possible applications of STS to biological cultures.

\newpage

\section{Materials and methods}

\subsection{Generation of simulated spike trains}
Spike trains were generated using NEST simulator. Networks were consistently made up of 80 \% excitatory neurons and 20 \% inhibitory neurons. We tested different average number of incoming excitatory connections per neuron, following biophysical realistic modelling described in  \cite{kobayashi2019reconstructing}. The average number of incoming excitatory connections per neuron was set to 3, 10, and 20. We tested multiple network sizes, from $n=50$ to $n=1000$. Each neuron received a fixed number of incoming synaptic connections, drawn independently within each population: excitatory and inhibitory inputs were sampled separately, with connection targets chosen at random from the corresponding presynaptic pool. A detailed description of simulations is given in Section~\ref{subsec:supp-sim}.

\subsection{Connectivity matrix }
From the original simulated data, we extract the connectivity matrix $A \in \{-1, 0, 1\}^{n \times n}$ that encodes the synaptic connectivity of a network of $n$ neurons, where the entry $ (A)_{ij}$ represents the directed interaction from neuron $i$ (presynaptic) to neuron $j$ (postsynaptic). Specifically:
\begin{itemize}
    \item $(A)_{ij} = 0$ indicates no synaptic connection from $i$ to $j $,
    \item $(A)_{ij} = 1$ indicates an excitatory synapse from $i$ to $j$,
    \item $(A)_{ij} = -1$ indicates an inhibitory synapse from $i$ to $j$.
\end{itemize}

\subsection{Neuron Hiding and Doubling}
Let $\mathcal{N} = \{1, 2, \dots, n\}$ denote the full set of neurons in the simulated network, and let $N_i = \{t_{i,1}, t_{i,2}, \dots, t_{i,n_i}\}$ represent the set of spike times for neuron $i \in \mathcal{N}$.

\subsubsection{Neuron hiding}
Let $p_{\text{hide}} \in [0, 1]$ be the probability of hiding a neuron. We sample a subset $\mathcal{H} \subset \mathcal{N}$, where each neuron $i \in \mathcal{N}$ can be hidden with probability $p_{\text{hide}}$ independently of the others. These neurons are considered unobserved. Spike trains from neurons in $\mathcal{H}$ are removed. The visible neuron set is $\mathcal{V} = \mathcal{N} \setminus \mathcal{H}$

\subsubsection{Neuron doubling}
Let $p_{\text{dup}} \in [0, 1]$ be the fraction of visible neurons to duplicate, and $p_{\text{rep}} \in [0, 1]$ the fraction of spikes to replicate for those duplicated neurons. We sample a subset $\mathcal{D} \subset \mathcal{V}$, where each neuron $i \in \mathcal{V}$ can be duplicated with probability $p_{\text{dup}}$ independently of the others: $\mathbb{E}[|\mathcal{D}|] = p_{\text{dup}} \cdot |\mathcal{V}|$.

For each neuron $i \in \mathcal{D}$, we define a corresponding duplicated neuron $d_i \notin \mathcal{N}$. For each spike time $t_{i,\ell} \in N_i$, a spike is independently included in $N_{d_i}$ with probability $p_{\text{rep}}$, sampled i.i.d. across all $\ell$. To get a realistic double, we provide a lag between $i$ and $d_i$ shifting each spike $t_{d_i,\ell} \in N_{d_i}$. Each duplicated spike time $t_{d_i,\ell} \in N_{d_i}$ is delayed by an independent offset $\varepsilon_{d_i,\ell}$ sampled uniformly at random from the interval $[0.5, 1]$~ms, $\varepsilon_{d_i,\ell} \sim \mathcal{U}(0.5\,\text{ms}, 1\,\text{ms})$, such that:

\begin{equation}
t_{d_i,\ell} = t_{i,\ell} + \varepsilon_{d_i,\ell}
\end{equation}
The new effective set of observed neurons is:
\begin{equation}
\mathcal{V}' = \mathcal{V} \cup \{d_i \mid i \in \mathcal{D} \}
\end{equation}
and the total observed spike data becomes:
\begin{equation}
N_{obs} = \{ N_i, i \in \mathcal{V}' \} 
\end{equation}

These manipulations simulate partial observability and spike sorting ambiguity in biological datasets. Hidden neurons represent those not recorded, while duplicated neurons simulate artifacts caused by the same neuron being recorded on multiple channels. For simulations, we set $p_{\text{hide}} =0.5$, $p_{\text{dup}} = 0.1$ and  $p_{\text{rep}} =0.5$.

\subsection{Effective connectivity matrix after hiding and doubling}

\subsubsection{Hiding neurons}
\noindent
Let $\mathcal{H} \subset \{1, \dots, n\}$ be the set of hidden neuron indices, and $\mathcal{V} = \{1, \dots, n\} \setminus \mathcal{H}$ the set of visible neurons. We define a reduced connectivity matrix $A_{\text{v}} \in \{-1, 0, 1\}^{|\mathcal{V}| \times |\mathcal{V}|}$, constructed by selecting only the rows and columns of $A$ corresponding to visible neurons:
\begin{equation}
 A_{\text{v}} = A[\mathcal{V}, \mathcal{V}]
\end{equation}
This matrix encodes the synaptic connectivity among observed neurons, assuming no knowledge about hidden ones.

\subsubsection{Doubling neurons}
\begin{figure}
    \centering
    \includegraphics[width = .8\textwidth]{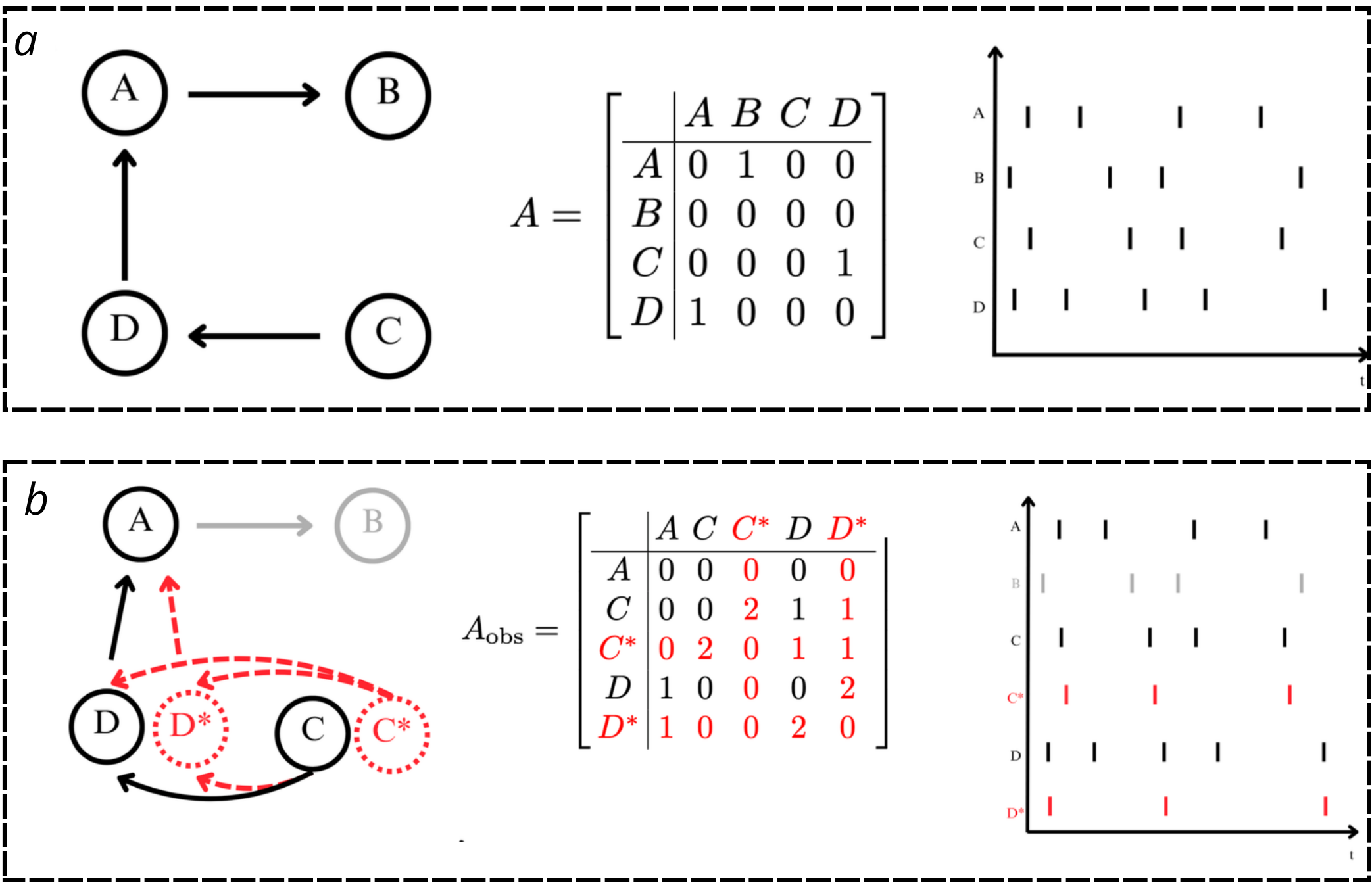}
    \caption{Neuron hiding and duplication effects on connectivity and spike train data. \textit{a}, Left: original network consisting of neurons $A$, $B$, $C$, and $D$. Directed edges indicate excitatory synaptic connections: $A\to B$, $C \to D$, and $D \to A$. Centre: connectivity matrix $A$ corresponding to the full network. Right: raster plot showing spike trains of all neurons. \textit{b}, left: modified network after hiding neuron $B$ (in grey) and duplicating neurons $C$ and $D$ (respectively $C^*$ and $D^*$, in red). The duplicate inherits the same connectivity as the original (red dotted arrows). Centre: observed effective connectivity matrix $A_{\text{obs}}$ after hiding and duplication. Right: raster plot after hiding $B$ and duplicating $C$ and $D$. Spikes from $B$ are hidden (grey), while $C^*$ ($D^*$) shows a subset of spikes from $C$ ($D$), shifted slightly in time (in red). }
    \label{fig-methods-duplication}
\end{figure}

\noindent
For each duplicated neuron $i \in \mathcal{D} \subset \mathcal{V}$, we introduce a synthetic neuron $d_i \notin \{1,\dots,n\}$ (see Figure~\ref{fig-methods-duplication}). The new neuron $d_i$ is a copy of $i$, with altered spike times but no change in synaptic connectivity. Thus, for each duplicated neuron pair $i \in \mathcal{D}$ and its duplicate $d_i$, we define $A_{\text{obs}} \in \mathbb{R}^{|\mathcal{V}'| \times |\mathcal{V}'|}$ such that:
\[
\begin{aligned}
A_{\text{obs}}(d_i, j) &= A_{\text{obs}}(i, j), && \forall j \in \mathcal{V}' \\
A_{\text{obs}}(j, d_i) &= A_{\text{obs}}(j, i), && \forall j \in \mathcal{V}' \\
A_{\text{obs}}(i, d_i) &= A_{\text{obs}}(d_i, i) = 2
\end{aligned}
\]

\subsection{Connectivity estimation}
\subsubsection{GLMCC estimation}
GLMCC provides an estimated interaction intensity per neuron pair, characterised by a scalar value \citep{kobayashi2019reconstructing}. Interactions can therefore be reconstructed with different synaptic intensities. From the estimation $A_{\text{GLMCC}} \in \mathbb{R}^{n \times n}$ where $n = |\mathcal{V}'|$, we obtain its reduced version $A^{red}_{\text{GLMCC}}$ (see Equation \ref{eq:reduction-formula}). The cross-correlogram covered lags of $\pm 50$~ms. Bin size was set to 1~ms. The baseline was smoothed with a prior of strength $\beta = 10^4$. The coupling kernel had a time constant of $\tau = 4$~ms, and the synaptic delay was chosen for each pair from 1 to 4~ms, in 1~ms steps, as the value with the highest posterior. A connection was kept in each direction when the likelihood-ratio statistic, compared with the same model without that coupling, exceeded 15.14, the $\chi^2_1$ critical value at $\alpha = 10^{-4}$.

\subsubsection{ShinGLMCC estimation}
ShinGLMCC model is an updated model of GLMCC, that processes likewise the covariance of activity of pairs of neurons for inferring connectivity, but has some modifications in the way the modelled covariance behaves around lag zero \citep{tsubo2024nondifferentiable}. Similarly to GLMCC, the reconstructed interaction matrix provides quantitative information over the intensity of each interaction $A_{\text{s-GLMCC}} \in \mathbb{R}^{n \times n}$ and then we reduce the matrix. The cross-correlogram window was set to  $\pm 51$~ms (1~ms resolution). The slow component $a(t)$ was penalised with $\beta = 10^6$~ms$^3$. For each ordered pair, the model was fitted for every combination of synaptic time constant $\tau \in \{2, 3, 4\}$~ms and delay $d \in \{1, 2, 3\}$~ms, and the combination with the highest likelihood was kept. A connection was retained when twice the log-likelihood ratio against the model without coupling exceeded the $\chi^2_2$ critical value at $\alpha = 10^{-4}$.

\subsubsection{STS estimation}
\label{Hawkes+CC}
\noindent
 We reconstructed the connectivity following the framework proposed in \cite{lambert2018reconstructing}, setting $\delta = 2 \text{ms}$ and $k=10$, to cover a time window of potential interactions of 20ms. Interactions were categorised based on their temporal profiles. Self-interactions were excluded because of their tendency to represent the refractory period of the neuron itself rather than meaningful connectivity features such as autapses. Experimental evidence suggests that synaptic communication between presynaptic and postsynaptic neuron takes place in a relatively short time window \citep{tsodyks1997neural}. We then chose to label interactions as described in \ref{STS-intro}.
 
To ensure that the reconstructed interactions were not the result of the same neuron being recorded twice, we proceeded with a further filtering of reconstructed interactions. To do so, we relied on the observation of cross-correlograms. We analysed excitatory synaptic interactions and delayed interactions. Concerning synthetic data, cross-correlograms were computed using bin interval of 1ms, max lag $\pm$ 15ms. If the ratio between the highest and second-highest bins exceeded 4, the pair was labelled a duplicate, i.e. one neuron recorded twice (an example of CC comparison is available at Figure \ref{fig:interacs-cat}). For biological data, a slightly different version of the cross-correlogram discrimination was applied, in order to better handle experimental irregularities and the features of the bootstrap replicates. The bin size was set to 2 ms over a maximum lag of $\pm$ 16 ms, the ratio threshold was set to 2, and the test was applied only to pairs whose highest bin held at least 10 coincidences. Indeed, such a sharp level of correlation with respect to the other bins has no biological explanation besides the neural activity being considered twice. Given a certain sparsity parameter $\gamma$, we then obtained an estimated connectivity matrix $A_\text{STS}^{\gamma}\in \{-1,0, 1,2\}^{n \times n} $ where the entries are defined as:
\[
{A_\text{STS}^{\gamma}}_{i,j} =
\begin{cases}
-1 & \text{if } i \to j \text{ is estimated as inhibitory synapse}, \\
0 & \text{if } \text{ no interaction is estimated}, \\
+1 & \text{if } i \to j \text{ is estimated as excitatory synapse}, \\
2 & \text{if neuron } i \text{ and neuron } j \text{ are estimated to be duplicates}, \\
\end{cases}
\]
We define a symmetrised version of the estimated connectivity matrix $A_\text{STS}^{\gamma}$, denoted by $A^{\gamma,s}_\text{STS} \in \{-1, 0, 1, 2\}^{n \times n}$, where:
\[
A^{\gamma,s}_\text{STS}(i, j) = 
\begin{cases}
2 & \text{if } A^{\gamma}_\text{STS}(i, j) = 2 \text{ or } A_\text{STS}^{\gamma}(j, i) = 2, \\
A_\text{STS}^{\gamma}(i, j) & \text{otherwise}.
\end{cases}
\]
This enforces symmetry on the duplicate relation while preserving the original directional synaptic estimates.

\subsubsection{Correction of duplicate interactions}
The STS method enables the detection of neurons recorded multiple times.
When a pair $(i, j)$ is identified as a duplicate, we set $A^{\gamma,s}_\text{STS}(i, j) = A^{\gamma,s}_\text{STS}(j, i) = 2$
in both directions. We then group all mutually identified duplicates into equivalence
classes $\mathcal{C}_1, \dots, \mathcal{C}_P$, where every pair of neurons within a
given class $\mathcal{C}_w$ is flagged as a duplicate of the same underlying unit.

Since neurons within the same class are considered to be the same biological neuron, we expect them to share identical outgoing and incoming connections. In practice, however, the Hawkes estimation may assign slightly different connectivity to each copy. We therefore correct these inconsistencies by taking a consensus: for each target neuron $s \notin \mathcal{C}_w$, we look at the outgoing connections estimated for all members of $\mathcal{C}_w$ toward $s$. If the non-zero estimates all agree on the same sign — even if some members have a zero estimate — we assign that value uniformly to every member of the class. Disagreement is only considered problematic when estimates carry opposite signs (e.g. one copy estimated as excitatory and another as inhibitory), in which case we conservatively set the connection to zero. The same procedure is applied symmetrically for incoming connections. The result is a corrected matrix $\hat{A}^\gamma_{\text{STS}} \in \{-1, 0, 1, 2\}^{n \times n}$ in which all duplicates within a class share a coherent connectivity profile.

\subsubsection{Bootstrapping}
\begin{figure}
    \centering
    \includegraphics[width = 0.95 \textwidth]{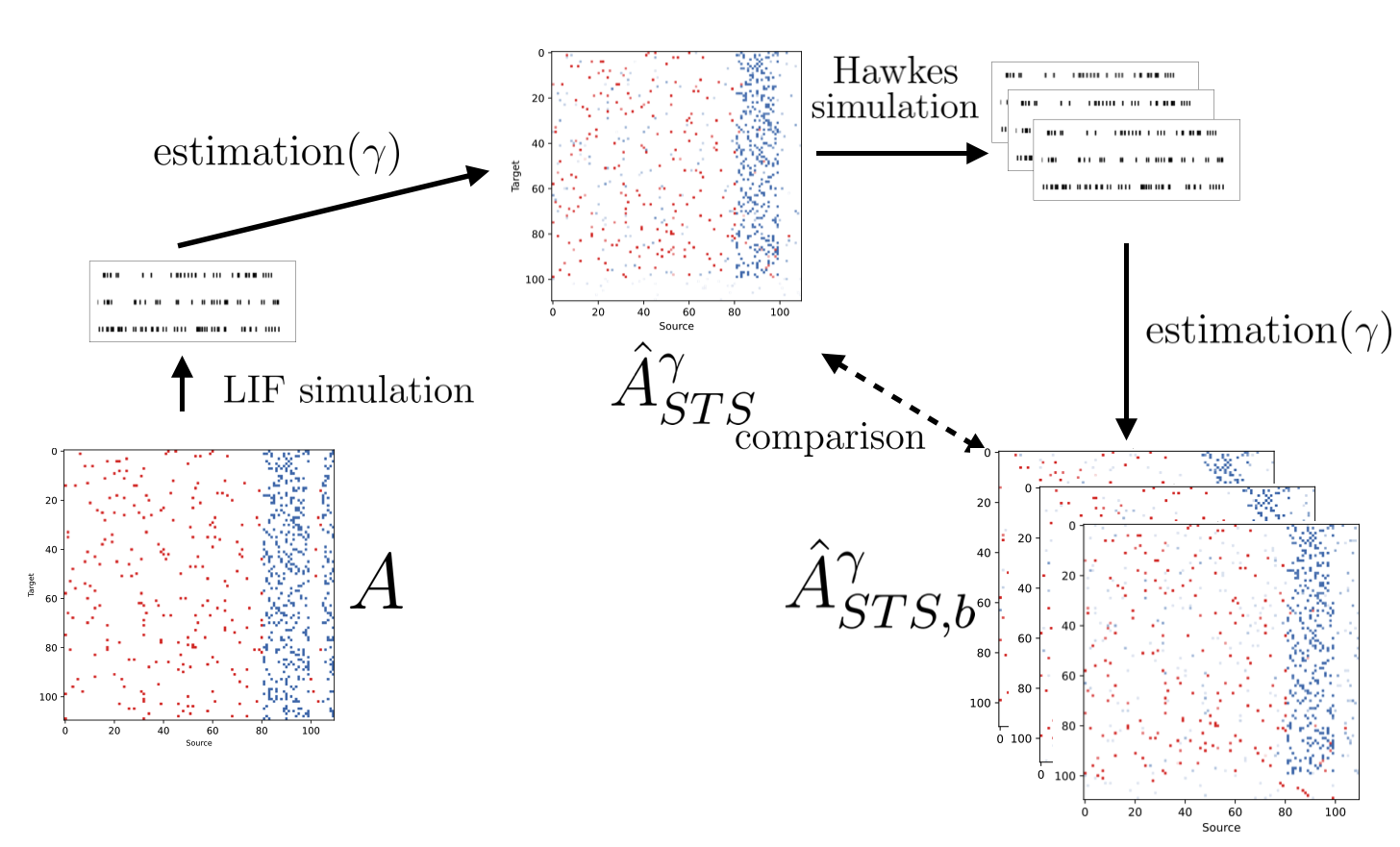}
    \caption{Calibration of the sparsity parameter $\gamma$. A LIF network with ground-truth connectivity $A$ is simulated, and the STS method is fitted to the resulting spike trains with a given $\gamma$. The fitted Hawkes model is then used as a generative model: independent sets of spike trains are simulated from it, and the STS method is re-applied. Agreement between $\hat{A}_{STS,b}^\gamma$ and $\hat{A}_{\text{STS}}^\gamma$ measures how well the model recovers its own estimate. The comparison never involves $A$, so the procedure applies unchanged to experimental recordings, where the ground truth is unknown. In the connectivity matrices, excitatory interactions are shown in red and inhibitory interactions in blue. For $\hat{A}_{\text{STS}}^\gamma$ and $\hat{A}_{\text{STS},b}^\gamma$, colour transparency encodes the fraction of bootstrap replicates in which each connection was detected: fully opaque entries were recovered in all $B = 10$ bootstraps (likely true interactions present in $A$), while lighter entries were detected in fewer replicates (likely noise).}
    \label{fig:gamma-calib-scheme}
\end{figure}

While GLMCC systematically produces an elevated FD-eR regardless of network size and density, and ShinGLMCC suppresses false positives at the cost of near-total loss of sensitivity, the STS estimator provides a tuneable trade-off between the two via its sparsity hyperparameter $\gamma$. However, the choice of $\gamma$ is critical: low values estimate dense graphs with many false positives, while high values may discard true connections. In experimental settings, where ground truth connectivity is unavailable, selecting an appropriate $\gamma$ requires a data-driven calibration procedure. The following self-calibration approach based on parametric bootstrap has therefore been developed. A schematic representation is presented in Figure \ref{fig:gamma-calib-scheme}. Given an observed spike train recording, STS is run at a given $\gamma$. Such estimation returns a set of estimated Hawkes parameters, $\hat \theta^\gamma = \{\hat{\mu}, \hat{h}_{j \to i} \}$. From it the primary connectivity estimate $\hat{A}_{\text{STS}}^\gamma$ is retrieved. $\hat \theta^\gamma$ is then used as a generative model: we simulate $B = 10$ independent spike train realisations from it, using a Hawkes process with the same kernel structure and recording duration as the original data. The connectivity estimate $\hat{A}_{\text{STS}}^\gamma$ is not directly used for the simulation because not all neurons of the network are observed: since only a subset of them is available, indirect interactions that are not directly accessible in the connectivity matrix itself can still be meaningful for describing broader chain motifs or unmeasured neurons. For each bootstrap realisation $b \in {1, \ldots, B}$, we re-run the Lasso at the same $\gamma$ to obtain a new connectivity estimate $\hat{A}_{\text{STS},b}^\gamma$, and compare it against $\hat{A}_{\text{STS}}^\gamma$ via a confusion matrix, treating $\hat{A}_{\text{STS}}^\gamma$ as the reference. From each $\hat{A}^\gamma_{\text{STS},b}$ TP-eR and FD-eR values are retrieved and averaged in order to obtain $\overline{\text{TP-eR}}$ and $\overline{\text{FD-eR}}$. The consistency criterion is as follows: if $\hat \theta^\gamma$ faithfully represents the underlying connectivity, networks simulated from it should produce spike trains whose re-estimated connectivity closely matches $\hat{A}_{\text{STS}}^\gamma$. A high FD-eR between $\hat{A}_{\text{STS},b}^\gamma$ and $\hat{A}_{\text{STS}}^\gamma$, averaged over the $B$ replicates, indicates that the dynamics generated by $\hat \theta^\gamma$ are inconsistent with the original recording — signalling that $\hat{A}_{\text{STS}}^\gamma$ is overly dense and incorporates spurious connections driven by noise rather than true synaptic interactions. We therefore flag $\gamma$ as unreliable whenever the mean FD-eR across bootstrap samples exceeds $20\%$. To identify the optimal $\gamma$, we sweep from $\gamma = 0.1$ to $\gamma = 1.0$ in steps of $0.1$ ($B$ = 10) and retain the smallest value satisfying the $20\%$ FD-eR threshold — that is, the densest graph that remains internally consistent with the observed data. We did not investigate bigger values of $\gamma$ given the satisfactory results obtained for small values of $\gamma$, that made useless the estimation of sparser graphs.

This ensures that the selected reconstruction maximises sensitivity while keeping spurious detections under control.

\subsection{Matrices comparison}
\label{matrices comparison}
\noindent
Given a binarised prediction matrix $\widehat{A} \in \{0, 1\}^{n \times n} $ and its ground truth $A_{\text{obs}} \in \{0, 1\}^{n \times n}$, each pair falls into one of four categories, as summarised in Table~\ref{tab:confusion}.

\begin{table}[h]
\centering
\begin{tabular}{|c|c|c|}
\hline
\diagbox[width=8em]{Truth}{Prediction} & Connection ($\widehat{A}=1$) & No connection ($\widehat{A}=0$) \\ \hline
Connection ($A_{\text{obs}}=1$)    & TP & FN \\ \hline
No connection ($A_{\text{obs}}=0$) & FP & TN \\ \hline
\end{tabular}
\caption{Confusion matrix for connectivity inference. Each ordered pair of neurons is classified as a true positive (TP), false positive (FP), true negative (TN), or false negative (FN) according to the agreement between the binarised estimate $\widehat{A}$ and the ground truth $A_{\text{obs}}$.}
\label{tab:confusion}
\end{table}
From these counts, two complementary rates summarise performance. The True Positive Rate (TPR) is the proportion of real connections that are correctly recovered:
\begin{equation}
\label{eq::TPR}
\text{TPR} = \frac{\text{TP}}{\text{TP} + \text{FN}}.
\end{equation}
The False Discovery Rate (FDR) is the proportion of inferred connections that are in fact spurious:
\begin{equation}
\label{eq::FDR}
\text{FDR} = \frac{\text{FP}}{\text{FP} + \text{TP}}.
\end{equation}
Both quantities are bounded between 0 and 1: an ideal reconstruction attains a high TPR (no true connection missed) and a low FDR (no spurious detection). The excitatory and inhibitory rates reported throughout this work (TP-eR/FD-eR and TP-iR/FD-iR) are precisely TPR and FDR evaluated separately over the excitatory and inhibitory sub-populations of connections.
\subsection{Data collection and pre-processing}
\noindent
Brain organoids were developed and recorded following the guidelines presented in \cite{bertacchi2024fgf8}. Organoids' activity was recorded with Maxwell MaxOne HD-MEA (single-well chips). To detect the most active electrodes on the plate, we performed the protocol ``Activity Scan Assay'' (all electrodes scanned to see where the highest activity is present), followed by ``Network assay'' (individual electrodes recording the activity). Recordings lasted 300s (sampling rate of 20 kHz). The raw signal was band-pass filtered (150Hz-7kHz) and spike sorted using SpyKING CIRCUS algorithm \citep{yger2018spike}. We carefully tuned post-processing filtering. We removed neurons with firing rates smaller than 0.05Hz, with a signal-to-noise ratio (SNR) smaller than 5, or with an InterSpike Interval (ISI) violation threshold higher than 0.3. We visually inspected through the SpyKING CIRCUS GUI the validity of spike sorted traces.

\subsection{Statistical analysis}
All comparisons between the WNTi and FGF8 conditions were made at the level of the recording, which is the unit of replication throughout: each recording contributes a single value to every test, irrespective of the number of units it contains. Group differences were assessed with the two-sided Mann-Whitney $U$ test. All $p$-values were corrected using Bonferroni's rule ($m = 2$). 

\subsection{Retaining only the interactions recovered in every bootstrap replicate}
\label{sec:methods_tau}
The bootstrap used to select $\gamma$ also measures how reproducible each reconstructed interaction is. Let $\hat{A}^{\gamma}_{\text{STS}}$ be the categorised connectivity estimated on the recorded spike trains, and $\hat{A}^{\gamma}_{\text{STS},1}, \dots, \hat{A}^{\gamma}_{\text{STS},B}$ the connectivities estimated, with the same procedure and the same $\gamma$, on $B = 10$ bootstrap replicates, i.e.\ surrogate datasets simulated from the model fitted to that recording. The detection frequency of the ordered pair $i \to j$ is
\begin{equation}
    z_{ij} = \frac{1}{B}\,\#\bigl\{\, b \in \{1, \dots, B\} :
    \hat{A}^{\gamma}_{\text{STS},b,ij} = \hat{A}^{\gamma}_{\text{STS},ij} \,\bigr\}
    \;\in\; \Bigl\{0, \tfrac{1}{B}, \dots, 1\Bigr\}.
    \label{eq:detection_frequency}
\end{equation}
Given a threshold $Z \in [0, 1]$, an interaction of $\hat{A}^{\gamma}_{\text{STS}}$ is kept only if $z_{ij} \geq Z$, and it keeps the category (synaptic or delayed, excitatory or inhibitory) assigned on the recorded data. We set $Z = 1$, the most conservative choice: an interaction is retained only if it is recovered with the same category in all $B$ replicates. An interaction that the fitted model does not regenerate in every one of its own simulations cannot be told apart, within a single recording, from a fluctuation of the estimator, and is therefore discarded. Because the identity of a unit is read from its outgoing synaptic interactions, a unit whose outgoing synaptic interactions are all discarded becomes unclassified.

\begin{figure}
    \centering
    \includegraphics[width=0.99\textwidth]{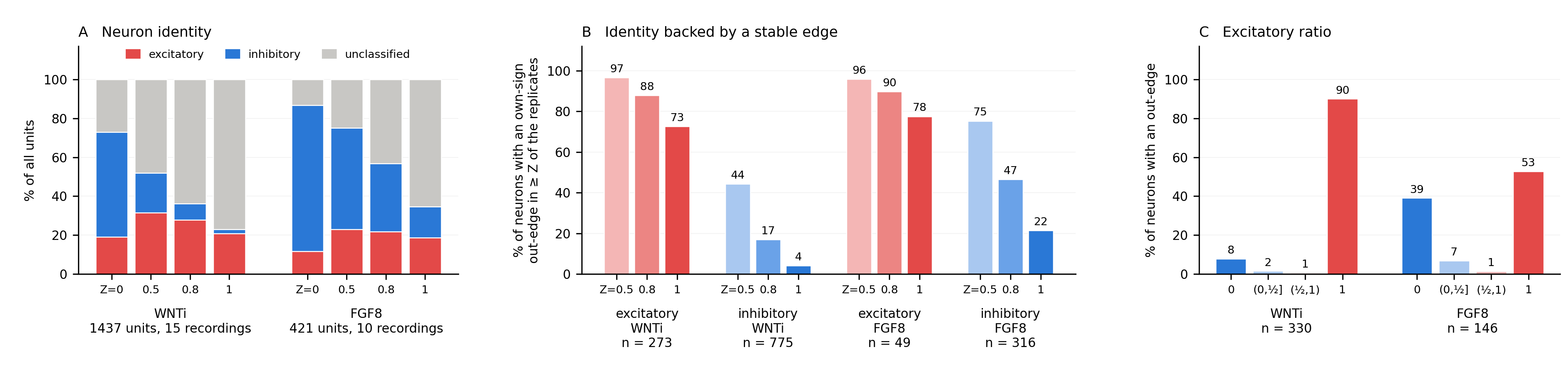}
    \caption{\textbf{Effect of the detection-frequency threshold $Z$ on unit identity.} (A) Units by identity, as a percentage of all units, after removing the interactions with $z_{ij} < Z$ ($Z = 0$: unfiltered network). Identity follows from the remaining outgoing synaptic interactions: excitatory if $ER_i \geq 0.5$, inhibitory otherwise, unclassified if none remains. (B) Among the units classified in the unfiltered network, the percentage that keep at least one outgoing synaptic interaction of their own sign with $z_{ij} \geq Z$. (C) Excitatory ratio $ER_i$ at $Z = 1$ of the classified units, in four classes ($ER_i = 0$, $0 < ER_i \leq 0.5$, $0.5 < ER_i < 1$, $ER_i = 1$); above each group, the share at exactly $0$ or $1$. Counts pooled over 15 WNTi and 10 FGF8 recordings ($1437$ and $421$ units).}
    \label{fig:Zthreshold}
\end{figure}

Figure~\ref{fig:Zthreshold} shows that the filter acts selectively. At $Z = 1$, $73\%$ (WNTi) and $78\%$ (FGF8) of the units classified as excitatory in the unfiltered network remain excitatory, against $4\%$ and $22\%$ of the units classified as inhibitory (Figure~\ref{fig:Zthreshold}B): excitatory interactions are far more reproducible across replicates than inhibitory ones. Most inhibitory labels of the unfiltered network thus rest on interactions that do not reproduce, and the inhibitory share falls from $54\%$ to $2\%$ of all units in WNTi and from $75\%$ to $16\%$ in FGF8, while the unclassified share rises from $27\%$ to $77\%$ and from $13\%$ to $65\%$ (Figure~\ref{fig:Zthreshold}A). The difference between conditions survives the filter: inhibitory units remain about seven times more frequent in FGF8 than in WNTi ($16\%$ against $2\%$ of all units), and inhibitory labels are more often backed by a reproducible interaction ($22\%$ against $4\%$). The price of the filter is a smaller number of classified units. Those that remain are clear-cut: almost all lie at $ER_i = 1$ (only excitatory outgoing synaptic interactions) or $ER_i = 0$ (only inhibitory ones), and very few emit interactions of both signs (Figure~\ref{fig:Zthreshold}C; Section~\ref{sec:methods_characterisation}).

\subsection{Characterisation of neurons from their outgoing interactions}
\label{sec:methods_characterisation}
Each recorded unit was assigned an identity from the sign balance of the synaptic interactions it emits. For a unit $i$, let $N_{\mathrm{Exc},i}$ and $N_{\mathrm{Inh},i}$ denote the numbers of its outgoing synaptic excitatory and synaptic inhibitory interactions, that is, of the interactions whose estimated kernel, summed over the first two bins ($0$--$4$\,ms), is positive or negative, respectively. Delayed interactions, self-interactions and pairs discarded by the cross-correlogram filter are excluded from both counts. The excitatory ratio is
\begin{equation}
ER_i = \frac{N_{\mathrm{Exc},i}}{N_{\mathrm{Exc},i} + N_{\mathrm{Inh},i}},
\label{eq:exc_ratio}
\end{equation}
which takes values in $[0,1]$, with $ER_i = 1$ when all outgoing synaptic interactions of unit $i$ are excitatory and $ER_i = 0$ when all are inhibitory. Units were classified as excitatory when $ER_i \geq 0.5$ and as inhibitory when $ER_i < 0.5$. Units emitting no synaptic interaction have an undefined ratio and were labelled unclassified; they are reported separately and never enter the per-condition proportions of classified units.

Identities were computed after the reproducibility filter of Section~\ref{sec:methods_tau}, that is, from the interactions recovered in all bootstrap replicates ($Z = 1$). Across the 25 recordings retained for analysis, $1858$ units were characterised, of which $476$ ($25.6\%$) emitted at least one outgoing synaptic interaction and could therefore be assigned an excitatory ratio; the remaining $1382$ units ($74.4\%$) were unclassified. The classified population comprised $330$ units in the WNTi condition and $146$ in the FGF8 condition.

Nothing in the estimation procedure constrains the sign of the interactions emitted by a given unit. Dale's principle, in its modern formulation, holds that a neuron releases the same neurotransmitter at all of its synaptic terminals and therefore exerts an effect of a single sign on its postsynaptic targets~\citep{strata1999dale}. A reconstruction consistent with this principle should place every classified unit at $ER_i = 0$ or $ER_i = 1$, and the departure from these extremes provides an independent check on the sign assignment, since the constraint is not imposed during estimation. Of the $476$ classified units, $457$ ($96.0\%$) lay exactly at $ER_i = 0$ or $ER_i = 1$ ($97.9\%$ in WNTi, $91.8\%$ in FGF8); the remaining $19$ ($4.0\%$) emitted interactions of both signs (Figure~\ref{fig:Zthreshold}C).

\subsection{Bicuculline}
\label{sec:methods-bic}
For Bicuculline treatment on FGF8 organoids (\SI{10}{\micro\Molar} Bicuculline; Abcam, ab120107), \SI{200}{\micro\liter} of medium were collected from the chip, mixed with Bicuculline, added back to the MEA chip and gently mixed by pipetting. Recordings were conducted before (control condition) and after (treatment condition) the addition of Bicuculline, with a minimum drug incubation period of 15 minutes before starting the treatment condition recording.

\subsubsection*{Funding}
\noindent
This work was supported by the Math-Vives PEPR, FinalSpark and the NeuroMod Call for International Projects 2025.

\subsubsection*{Declaration of generative AI and AI-assisted technologies in the manuscript preparation process.}
\noindent
During the preparation of this work the authors used Claude AI assistant to improve the fluency of the text and to debug code. After using these services, the authors reviewed and edited the content as needed and take full responsibility for the content of the published article.

\subsubsection*{CRediT authorship contribution statement}
\noindent
\textbf{Gregorio Rebecchi}: Conceptualization, Methodology, Software, Formal analysis,
Data curation, Writing -- original draft, Writing -- review \& editing.
\textbf{Moses Mugonza}: Software, Validation.
\textbf{Gilles Scarella}: Software, Data curation.
\textbf{Cuong Phi}: Software, Data curation.
\textbf{Evgenia Kartsaki}: Software.
\textbf{Michèle Studer}: Conceptualization.
\textbf{Michele Bertacchi}: Conceptualization, Resources, Investigation, Data curation.
\textbf{Ingrid Bethus}: Conceptualization, Methodology, Writing -- review \& editing,
Supervision.
\textbf{Patricia Reynaud-Bouret}: Conceptualization, Methodology,
Writing -- review \& editing, Supervision.

\newpage
\section*{Acknowledgements}
We thank Pierre Yger for his valuable help in spike sorting methodology and FinalSpark for the feedback and support throughout our work. 
\section{Supplementary}

\subsection{In silico simulations of neuronal networks}
\label{subsec:supp-sim}

\subsubsection{Leaky integrate-and-fire network model}
\label{sec:supp-lif}

All spike trains analysed in this study were generated with the NEST simulator \citep{gewaltig2007nest}. The network is a sparsely connected, inhibition-dominated random network of leaky integrate-and-fire (LIF) neurons in the tradition of \citet{brunel2000dynamics}; single-neuron parameters and the overall design follow the model family used by \citet{kobayashi2019reconstructing}. Every unit is an \texttt{iaf\_psc\_exp} neuron: a leaky integrator driven by exponentially decaying post-synaptic currents. Below threshold, the membrane potential $V_i$ of neuron $i$ obeys

\begin{equation}
  C_m \frac{\mathrm{d}V_i}{\mathrm{d}t}
  \;=\; -\frac{C_m}{\tau_m}\bigl(V_i(t) - E_L\bigr)
        \;+\; I^{\mathrm{syn}}_i(t) \;+\; I_e ,
  \label{eq:supp-lif}
\end{equation}

where $C_m$ is the membrane capacitance, $\tau_m$ the membrane time constant, $E_L$ the resting potential and $I_e$ a constant current injected into the neuron. When $V_i$ reaches the threshold $V_{\mathrm{th}}$ a spike is emitted and its time recorded; $V_i$ is then clamped to $V_{\mathrm{reset}}$ for an absolute refractory period $t_{\mathrm{ref}}$, after which integration resumes. The synaptic current collects the contributions of all afferents,

\begin{equation}
  I^{\mathrm{syn}}_i(t) \;=\; \sum_{j} \sum_{T_j \in N_j}
    w_{ji}\,
    \exp\!\left(-\frac{t - T_j - d}{\tau_{\mathrm{syn}}}\right)
    H\!\left(t - T_j - d\right),
  \label{eq:supp-syn}
\end{equation}

with $N_j$ the spike times of the pre-synaptic neuron $j$, $w_{ji}$ the synaptic weight, $d$ the transmission delay, $H(\cdot)$ the Heaviside function and $\tau_{\mathrm{syn}}$ the synaptic time constant. Each pre-synaptic spike therefore produces an instantaneous jump of $w_{ji}$ in the post-synaptic current, which subsequently decays exponentially. Excitatory and inhibitory synapses share the same time constant. Single-neuron parameters are listed in Table~\ref{tab:supp-neuron} and were held fixed across every condition.

\begin{table}
\centering
\caption{Single-neuron parameters, identical in all simulations.}
\label{tab:supp-neuron}
\begin{tabular}{llr}
\toprule
Symbol & Description & Value \\
\midrule
$C_m$                  & membrane capacitance                & $0.45$ pF \\
$\tau_m$               & membrane time constant              & $20.0$ ms \\
$\tau_{\mathrm{syn}}$  & synaptic time constant (exc.\ and inh.) & $0.5$ ms \\
$t_{\mathrm{ref}}$     & absolute refractory period          & $2.0$ ms \\
$E_L$                  & resting potential                   & $0.0$ mV \\
$V_{\mathrm{reset}}$   & reset potential                     & $0.0$ mV \\
$V_{\mathrm{th}}$      & firing threshold                    & $20.0$ mV \\
$V_i(0)$               & initial membrane potential          & $0.0$ mV \\
$d$                    & synaptic delay (all connections)    & $2.0$ ms \\
\bottomrule
\end{tabular}
\end{table}

\subsubsection{Firing-rate statistics}
\label{sec:supp-rates}

\begin{figure}[htbp]
\centering
\includegraphics[width=\textwidth]{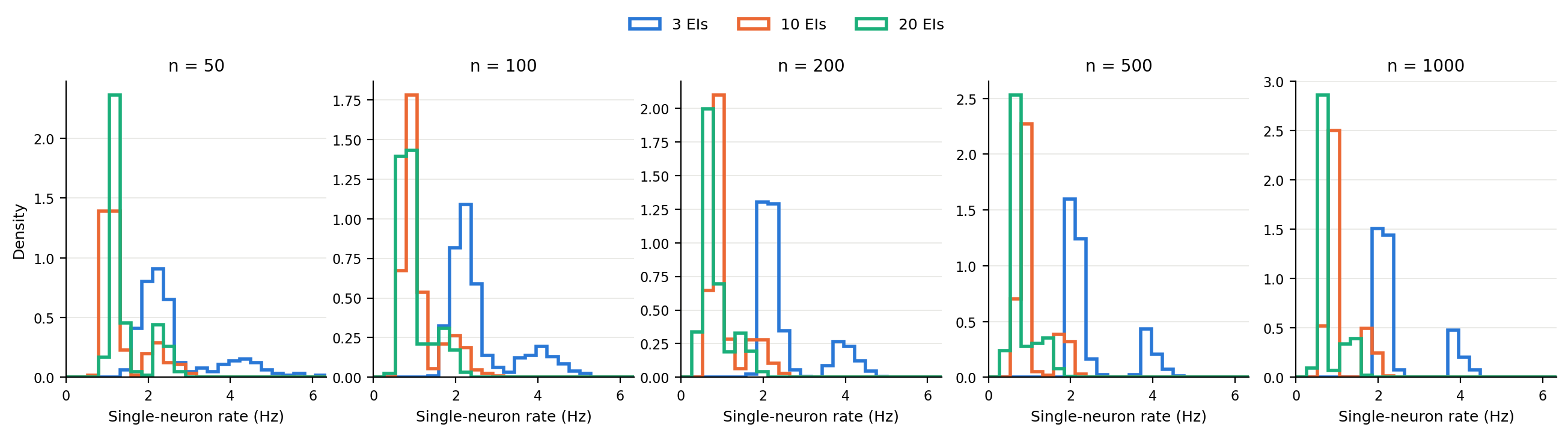}
\caption{\textbf{Firing rates are comparable across network sizes.} Columns: network size $n$. Colours: connectivity condition (3, 10 and 20 excitatory inputs). \textbf Distribution of single-neuron rates over the whole recording, pooled over seeds. The subsets of neurons with lower rate make up the excitatory population, the more active neurons on the other hand  the inhibitory population, which fires about twice as fast because of its stronger external drive.}
\label{fig:supp-rates}
\end{figure}

To check that the simulated activity was comparable across conditions and stationary over the recording, we computed firing rates pooling the excitatory and inhibitory populations, splitting for network size, connectivity condition and seed (Figure ~\ref{fig:supp-rates}). Conditions are named by their connectivity parameter $a$: 3, 10 and 20 excitatory inputs (EIs), following Table~\ref{tab:supp-setup}. Inhibitory neurons fire at about twice the rate of excitatory neurons in every condition. The population rate is flat over the $5400$~s recording in every condition.

\subsubsection{Network composition and connectivity}
\label{sec:supp-conn}

Each network has $n$ neurons, of which $80\%$ are excitatory and $20\%$ inhibitory. Network sizes $n \in \{50, 100, 200, 500, 1000\}$ were simulated.
 
Connectivity is generated with a fixed in-degree rule, following the work presented in \cite{kobayashi2019reconstructing}. Every neuron, excitatory or inhibitory, receives exactly $C_E$ afferents drawn uniformly at random from the excitatory population and $C_I$ afferents drawn uniformly at random from the inhibitory population, with

\begin{equation}
  C_E \;=\; \operatorname{round}\!\left(a\,\frac{n}{n_E}\right),
  \qquad
  C_I \;=\; 2\,C_E ,
  \label{eq:supp-indegree}
\end{equation}

where $a$ is the connectivity parameter that defines the experimental condition. Because $n_E = 0.8\,n$ by construction, the ratio $n/n_E = 1.25$ is independent of network size, so $C_E$ and $C_I$ are constant across all $n$. This is the fixed in-degree design whose consequences for the evaluation metrics are discussed in the main text: as $n$ grows, the number of true synapses grows linearly while the number of absent pairs grows quadratically. All excitatory synapses carry the same weight $J_{\mathrm{ex}} = 2$ pA and all inhibitory synapses the weight $J_{\mathrm{in}} = -15$ pA. Self-connections are not excluded by the rule, and multiple connections between the same ordered pair are permitted. Three connectivity conditions were used, corresponding to increasing recurrent density (Table~\ref{tab:supp-setup}). For $a = 10$ and $a = 20$, parameters were adopted from simulations presented in \cite{kobayashi2019reconstructing}. $a = 3$ average incoming excitatory interactions was a setup designed specifically for this work in order to deal with the smaller networks analysed in this specific framework. 

\begin{table}[htbp]
\centering
\caption{The three connectivity conditions. $a$ is the connectivity parameter of
Eq.~\eqref{eq:supp-indegree}; $C_E$ and $C_I$ are the resulting per-neuron
in-degrees, identical at every network size; $I_e$ is the constant current
injected into every neuron of both populations.}
\label{tab:supp-setup}
\begin{tabular}{lrrrr}
\toprule
 $a$ & $C_E$ & $C_I$ & $I_e$ (pA) \\
\midrule
3 &  4 &  8 & $-0.28$ \\
10 & 12 & 24 & $-0.32$ \\
20 & 25 & 50 & $-0.28$ \\
\bottomrule
\end{tabular}
\end{table}

\subsubsection{External drive}
\label{sec:supp-drive}

Each population receives independent Poisson input from a dedicated generator, connected to every neuron of that population with the excitatory weight $J_{\mathrm{ex}}$ and the delay $d$. The Poisson rates were set to $\nu_{\mathrm{ex}} = 550$ Hz for excitatory neurons and $\nu_{\mathrm{in}} = 600$ Hz for inhibitory neurons. 

\subsubsection{Simulation protocol and recorded output}
\label{sec:supp-output}

Simulations were integrated with a fixed time step of $\Delta t = 0.1$ ms. The kernel random number generator was initialised from a single master seed; five seeds ($123456$--$123460$) were used per condition, generating five independent realisations of network connectivity, external drive and spiking activity for every combination of network size and connectivity condition. All reported quantities are averaged over these five realisations.

Two recording simulation times were used: $5{,}400$ s ($90$ min) for the fully recorded condition and $900$ s ($15$ min) for the partially hidden condition. Simulation time was considerably smaller compared to \cite{kobayashi2019reconstructing}, set at $10{,}000$ s. Computational times for STS increased with small $\gamma$ and big network sizes. For some realisations, the estimation for big networks at $\gamma = 0.1$ was not run, given its computational cost and the limited interest of such dense estimates.

\subsubsection{Software environment and reproducibility}
\label{sec:supp-repro}

Simulations were run with NEST 2.20 for all conditions, with a single exception: the $n = 50$, average excitatory input = 3, for which that version could not complete the simulation. That specific condition was instead run under NEST 3.9. Experiments presented in this paper were carried out using the Grid'5000 testbed, supported by a scientific interest group hosted by Inria and including CNRS, RENATER and several Universities as well as other organizations (see \href{https://www.grid5000.fr}{https://www.grid5000.fr}). The estimation of Hawkes-type networks and bootstrap simulations were done with \textit{nm-bridge}, a C++ library with interfaces in R and Python. Documentation is available at \href{https://neuromod.gitlabpages.inria.fr/software/nm-bridge/}{https://neuromod.gitlabpages.inria.fr/software/nm-bridge/}. 

\subsection{Computational times}
\label{sec:supp_cost}
To compare their computational cost, STS, GLMCC and ShinGLMCC were run on the same 25 recordings (15 WNTi, 10 FGF8, 5-min recording), from the sorted spike trains to the final connectivity matrix. No GPU was used. For STS, the time covers the whole pipeline used in this study: the reconstruction of the connectivity matrix at each of the ten values of $\gamma$ (0.1 to 1.0), the simulation and re-estimation of the $B = 10$ parametric-bootstrap replicates at each $\gamma$ (110 reconstructions and 100 simulations per recording), and the categorisation of the interactions (cross-correlogram filter and category-match confidence, for which the spike trains of the replicates are regenerated). For GLMCC, it covers the computation of the cross-correlograms, the fit of every pair of units for the candidate delays and the likelihood-ratio test; for ShinGLMCC, the computation of the cross-correlograms, the fit of every pair for the nine combinations of delay and time constant, and the selection of the best fit.

Overall, STS took longer time to estimate connectivity compared to GLMCC and ShinGLMCC. Computation time grew with network size as $N^{3.0}$ (95\,\% CI 2.4--3.6) for STS, $N^{1.8}$ (95\,\% CI 1.4--2.2) for GLMCC and $N^{1.0}$ (95\,\% CI 0.8--1.2) for ShinGLMCC. At a given network size, the STS time also increased with the number of spikes, as both the Hawkes-Lasso estimation and the simulation of the replicates work on every spike, whereas GLMCC and ShinGLMCC fit each pair on a cross-correlogram of fixed size.

\begin{figure}[t]
  \centering
  \includegraphics[width=0.75\linewidth]{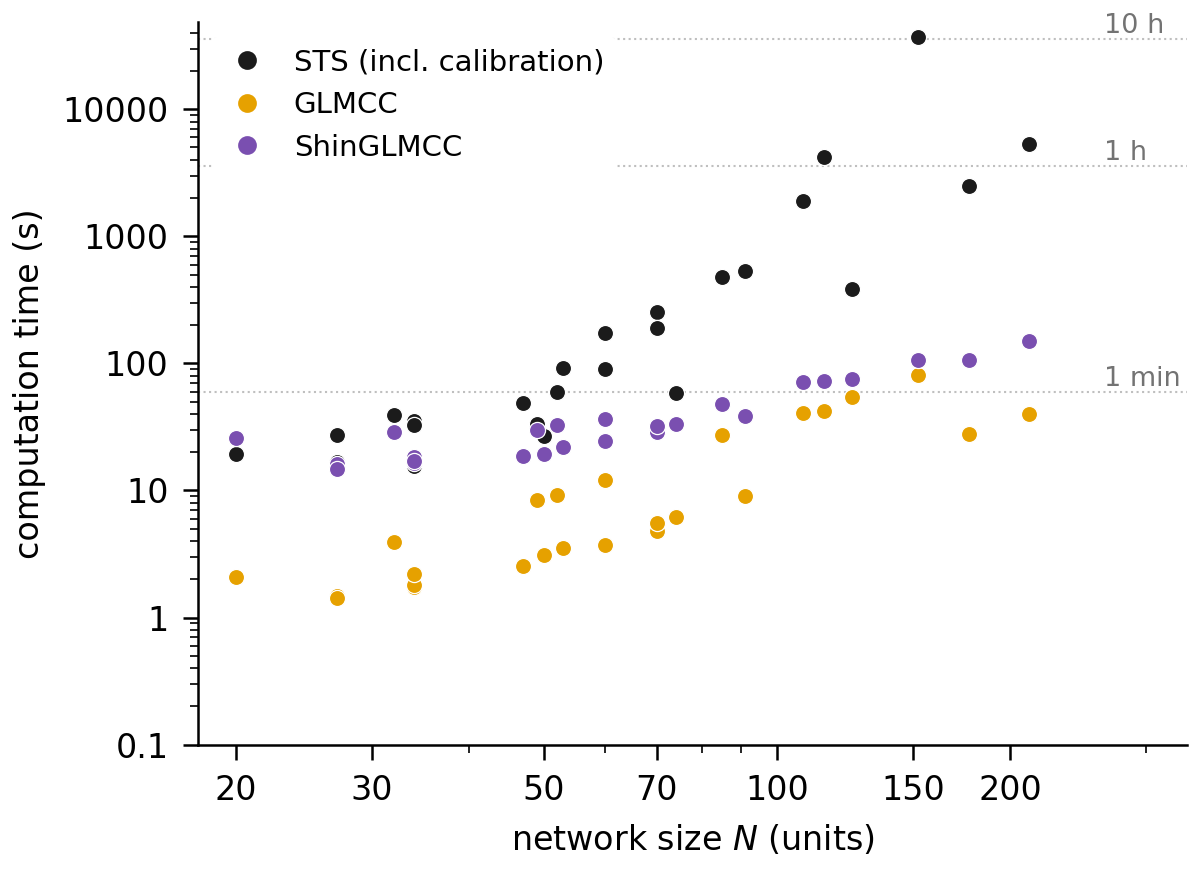}
  \caption{\textbf{Computation time of STS, GLMCC and ShinGLMCC on the HD-MEA
  recordings.} Wall-clock time per recording against network size for the 25 recordings, log--log axes. STS: complete analysis (reconstruction and parametric-bootstrap calibration at ten values of $\gamma$, categorisation of the interactions). Dotted lines: 1~min, 1~h and 10~h.}
  \label{fig:computation-times}
\end{figure}

\subsection{On the choice of FD-eR rather than TN-eR}
\label{sec:supp-fder-tner}

Any rule that picks a ``best'' reconstruction must gate on some measure of error. Two are natural candidates. The true-negative rate, $\text{TN-eR}$, asks what fraction of the non-connections a method correctly leaves out; the false-discovery rate, $\text{FD-eR}$, asks what fraction of the connections a method reports are wrong. The choice between the two metrics changes which method we would recommend in most of the conditions we tested. Here we set out the reason: first in a single reconstruction, where the mechanism is visible; then analytically, where it is shown to worsen with network size; and finally in the selection tables themselves, where the recommendation changes.

\subsubsection{FD-eR and TN-eR application in simulated connectivity estimation }
\label{sec:supp-example}

The aggregate curves of Sections~\ref{section-res-full} and \ref{section-res-lab} summarise each reconstruction by several different rates, preventing to access directly the structure of the errors. To make such architecture visible we examine one condition in full: lab case $3$~EIs, $n=100$ simulated neurons (seed $123456$). Half the population is hidden and five of the observed neurons are duplicated, so the reconstruction is defined on $55$ recorded units, carrying $144$ excitatory and $184$ inhibitory synapses in the ground-truth connectivity matrix $A_{\text{obs}}$. We compare the two methods that the two candidate gates single out here: STS, selected picking up the method with highest TP-eR under $\text{FD-eR}\leq0.20$, and GLMCC, selected picking up the method with highest TP-eR under $\text{TN-eR}\geq0.95$.

\begin{figure}
    \centering
    \includegraphics[width= .95 \textwidth]{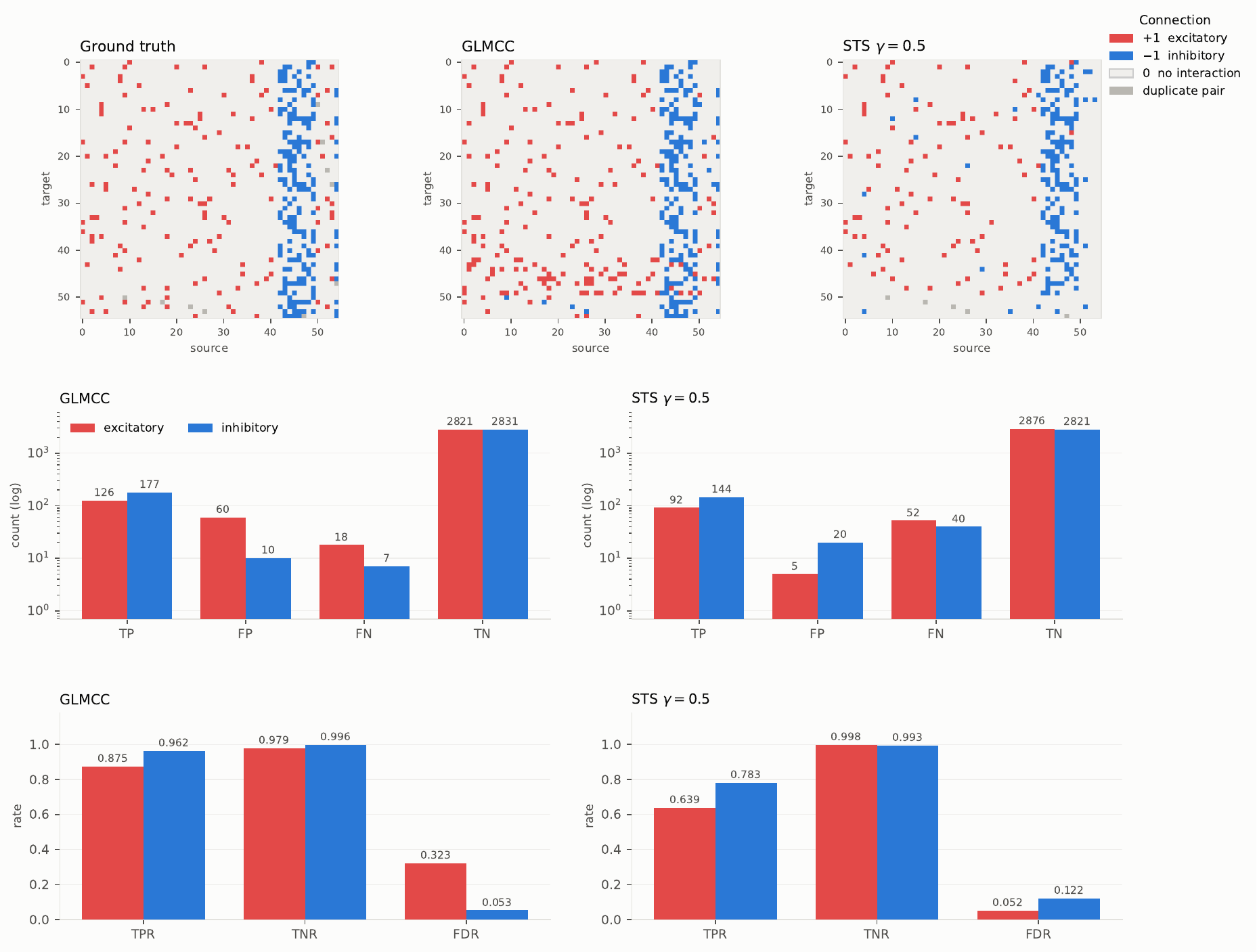}
    \caption[Detailed reconstruction, $3$~EIs, $M=100$]{%
    \textbf{Top:} ground-truth connectivity and the GLMCC and STS reconstructions. \textbf{Middle:} absolute confusion counts. \textbf{Bottom:} the derived rates. Excitatory in red, inhibitory in blue throughout. GLMCC is the more sensitive estimator for excitation ($126$ of $144$ synapses recovered, against $92$ for STS), so a criterion built on TN-eR selects GLMCC. Yet $60$ of the $186$ excitatory connections it reports do not exist.}
    \label{fig:supp-example}
\end{figure}

Figure~\ref{fig:supp-example} shows the ground-truth matrix and the two reconstructions, together with the absolute confusion counts and the derived rates for both synapse types. For excitatory synapses GLMCC recovers $126$ of the $144$ true connections ($\text{TP-eR}=0.88$) against $92$ for STS ($\text{TP-eR}=0.64$), while its True-Negative excitatory Rate, $0.98$, sits comfortably above any plausible threshold. Judged on sensitivity and  specificity together, GLMCC dominates: it finds more of the excitatory network and appears to reject non-connections essentially as well.

Under $\text{FD-eR}$ the conclusion reverses. GLMCC reports $186$ excitatory connections, of which $60$ do not exist ($\text{FD-eR}=0.32$): roughly one in three edges an experimenter would read off the estimated matrix is spurious. STS reports $97$ and is wrong about $5$ ($\text{FD-eR}=0.05$). The two rates disagree because they are normalised by different quantities. Non-connections outnumber excitatory connections by $20{:}1$ in this condition, so the $60$ false positives are diluted against $2881$ negatives, moving $\text{TN-eR}$ close to 1; normalised instead against the $186$ predicted positives --- the set a reader of a reconstructed connectome actually inspects--- those same $60$ errors dominate.

The position of false positives suggests, moreover, that their distribution is not random. Of the $60$ spurious excitatory edges reported by GLMCC, $55$ terminate on an inhibitory neuron, although inhibitory units make up only $9$ of the $55$ recorded cells ($16\%$). The errors are therefore overwhelmingly putative excitatory projections onto inhibitory cells. This is the signature we would expect from a correlation-based estimator: an excitatory cell and an inhibitory neuron, the latter firing at an intrinsically higher rate, might fire in near-synchrony independently, and a cross-correlogram peak at short latency is read as a monosynaptic excitatory connection even though none exists.

The same example also exposes how much data each estimator needs, since the duplication procedure provides a direct test of efficiency. Five recorded units are duplicates, and duplicated spike trains carry approximately half the spikes of the original traces; the corresponding rows and columns are the last five of each matrix. Restricted to pairs involving at least one duplicated unit, GLMCC recovers $17$ of $31$ excitatory connections and $33$ of $35$ inhibitory ones. STS recovers none of the excitatory connections ($0/31$) and one of the inhibitory ones ($1/35$), while performing fairly good on the remaining pairs. Hiding half of the available information therefore removes almost all of the STS signal while leaving GLMCC partially effective: the regularised Hawkes estimator needs a longer effective recording before its penalty term stops suppressing a coefficient.

The two methods thus fail in different directions, and the choice of summary statistic decides which failure is visible. GLMCC is the more sensitive and the more robust to short recordings, but pays with a false-discovery rate above $30\%$. STS is markedly more conservative, at the cost of missing a third of the network and of failing
outright on weakly sampled units. $\text{TN-eR}$ cannot express this trade-off, because it is close to saturation for both; $\text{FD-eR}$ can.

\subsubsection{The discrepancy widens with network size}
\label{suppl-fder}

The example above is not a peculiarity of $n=100$. The way $\text{FD-eR}$ grows with network size can be recovered analytically, without running any estimator, once the excitatory in-degree $q$, $\text{TP-eR}$, $\text{TN-eR}$ and the network size $n$ are fixed.

Excitatory detection is a binary classification over all $n^2$ ordered pairs of neurons. Our networks are generated with a fixed excitatory in-degree, so every neuron receives the same number $C_E$ of incoming excitatory connections and the number of true excitatory edges is $N_{\text{pos}} = C_En$, leaving $N_{\text{neg}} = n^2 - C_En$ negatives. Fixing $\text{TP-eR}$ and $\text{TN-eR}$ then determines the full confusion matrix by simple proportions, since they give the fraction of the $N_{\text{pos}}$ positives and $N_{\text{neg}}$ negatives that are correctly classified and their complements give the false negatives and false positives. Substituting into $\text{FD-eR} = \text{FP}/(\text{FP}+\text{TP})$ and simplifying leaves a single
closed-form expression,
\begin{equation}
\label{eq:supp-fder}
\text{FD-eR}(n) \;=\; \frac{n-C_E}{n-C_E+C}
\;\approx\; \frac{n}{n+C},
\qquad
C \;=\; \frac{\text{TP-eR}\cdot C_E}{1-\text{TN-eR}},
\end{equation}
where the constant $C$ absorbs all the parameters and the approximation holds for $n \gg C_E$.

\begin{figure}
    \centering
    \includegraphics[width=\textwidth]{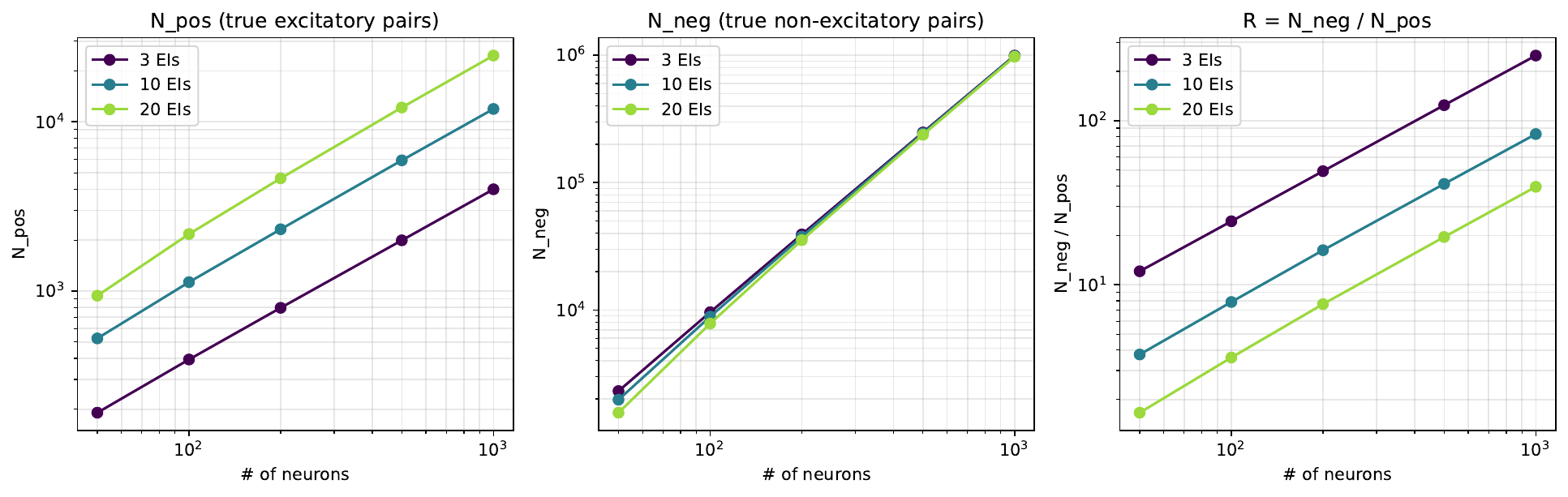}
    \caption{Fixed in-degree connectivity leads to a quadratic inflation of non-connections and renders the true-negative rate an unreliable performance metric at large network sizes. \textbf{Left:} number of true excitatory pairs against network size for the three connectivity regimes. Because the in-degree is fixed, each neuron receives a constant number of excitatory inputs regardless of network size, so $N_{\rm pos}$ grows linearly with $n$. \textbf{Centre:} number of true non-excitatory pairs for the same three regimes. The total number of directed pairs is $n^2$, and since $N_{\rm pos} \sim \mathcal{O}(n)$ it follows that $N_{\rm neg} \sim \mathcal{O}(n^2)$ --- a slope of $2$ on log-log axes, against the slope of $1$ in the left panel. The three regimes converge to nearly identical $N_{\rm neg}$ as $n$ grows, since the vast majority of pairs are unconnected in all three. \textbf{Right:} imbalance ratio $R = N_{\rm neg}/N_{\rm pos}$ against $n$. With $N_{\rm neg}$ quadratic and $N_{\rm pos}$ linear, $R$ grows linearly with $n$.}
    \label{fig:quadratic_scaling}
\end{figure}

Equation~\eqref{eq:supp-fder} makes explicit why a high $\text{TN-eR}$ can coexist with a high $\text{FD-eR}$, and why the gap must widen: with negatives growing as $n^2$ and true edges only as $n$, even a small and constant false-positive rate generates enough false positives to swamp the true detections. $\text{FD-eR}$ approaches $1$ as $n$ grows for any fixed $\text{TN-eR}<1$, whereas $\text{TN-eR}$ stays close to 1 and cannot discriminate between methods. Figure~\ref{fig:quadratic_scaling} shows the two scalings and the imbalance they produce.

\subsubsection{Consequence for method selection}
\label{sec:supp-tnr-tables}

Tables~\ref{table-rec-ideal-tnr-exc} and~\ref{table-rec-lab-tnr-exc} apply the alternative gate to the same data: a method is admitted if $\text{TN-eR}\geq0.95$, and among the admitted the one with the highest $\text{TP-eR}$ is selected, subject to the same $\text{TP-eR}>0.5$ floor used in the main text. Comparison with Tables~\ref{table-rec-ideal} and~\ref{table-rec-lab} shows the effect of the change.

In the ideal setup the gate admits GLMCC alongside STS from $n=200$ upwards and selects it outright at $n\geq500$ for the two denser regimes. In the lab case the shift is starker still: GLMCC is selected in every condition from $n=100$ onwards where any method qualifies at all. These are precisely the conditions in which, as Equation~\eqref{eq:supp-fder} predicts and Figure~\ref{fig:supp-example} illustrates, a high $\text{TN-eR}$ is compatible with a false-discovery rate of a third or more. The recommendation produced by the $\text{TN-eR}$ gate is therefore not a different but equally defensible reading of the same evidence; it is a reading that systematically favours the estimator whose reported connectome is most contaminated. For this reason the selection rule used throughout the main text conditions on the predicted positives.

\begin{table}
\caption{Best reconstruction for 90 minutes recordings, ideal setup, selection on
$\text{TN-eR}\geq0.95$ and highest $\text{TP-eR}>0.5$. Compare with
Table~\ref{table-rec-ideal}.}
\label{table-rec-ideal-tnr-exc}
\centering
\begin{tabular}{|c|c|c|c|c|c|}
\hline
\diagbox{Condition}{Neurons} & 50 & 100 & 200 & 500 & 1000\\ \hline
3 EIs & $\text{STS}_{\gamma = 1, 1.5, 2}$ & $\text{STS}_{\gamma = 0.5, 1, 1.5}$ & $\text{STS}_{\gamma = 0.5, 1, 1.5}$, $\text{GLMCC}$ & $\text{STS}_{\gamma = 0.5, 1}$, $\text{GLMCC}$ & $\text{STS}_{\gamma = 0.5, 1}$, $\text{GLMCC}$ \\ \hline
10 EIs & $\text{STS}_{\gamma = 1.5}$ & $\text{STS}_{\gamma = 0.5}$ & $\text{STS}_{\gamma = 0.5}$ & $\text{GLMCC}$ & $\text{GLMCC}$ \\ \hline
20 EIs & - & - & $\text{STS}_{\gamma = 0.5}$ & $\text{GLMCC}$ & $\text{GLMCC}$ \\ \hline
\end{tabular}
\end{table}

\begin{table}
\caption{Best reconstruction for 15 minutes recordings, lab case setup, selection on
$\text{TN-eR}\geq0.95$ and highest $\text{TP-eR}>0.5$. Compare with
Table~\ref{table-rec-lab}.}
\label{table-rec-lab-tnr-exc}
\centering
\begin{tabular}{|c|c|c|c|c|c|}
\hline
\diagbox{Condition}{Neurons} & 50 & 100 & 200 & 500 & 1000\\ \hline
3 EIs & $\text{STS}_{\gamma = .5}$ & $\text{GLMCC}$ & $\text{GLMCC}$ & $\text{GLMCC}$ & $\text{GLMCC}$ \\ \hline
10 EIs & $\text{STS}_{\gamma = .5}$ & $\text{GLMCC}$ & - & - & - \\ \hline
20 EIs & - & - & - & - & - \\ \hline
\end{tabular}
\end{table}

\bibliographystyle{apalike}
\clearpage 
\bibliography{sample}
\end{document}